\documentclass[10pt,aps,prb,superscriptaddress,twocolumn,floatfix]{revtex4-2}

\usepackage{graphicx}
\usepackage{xcolor}
\usepackage{url} 
\usepackage{hyperref} 
\usepackage{dcolumn}
\usepackage{bm}
\usepackage{multirow}
\usepackage[symbol]{footmisc}
\usepackage{amsmath,amssymb,amsfonts}
\usepackage{subfigure}
\newcommand{\m}{\mathbf}

\newcommand{\be}{\begin{eqnarray}}
\newcommand{\ee}{\end{eqnarray}}
\newcommand{\nn}{\nonumber}
\newcommand{\ve}{\varepsilon}
\renewcommand{\d}{\dagger}

\newcommand{\EGA}{EuGa$_2$Al$_2$}

\begin{document}

\hypersetup{pdftitle={Competing Double-Q Orders in a Frustrated Tetragonal Antiferromagnet EuGa2Al2},pdfauthor={Victor Ukleev et al.}}
\title{Competing Double-Q Orders in a Frustrated Tetragonal Antiferromagnet EuGa$_2$Al$_2$}

\author{Victor Ukleev}
\email{victor.ukleev@helmholtz-berlin.de}
\affiliation{Helmholtz-Zentrum Berlin f\"ur Materialien und Energie GmbH, D-12489 Berlin, Germany}

\author{Oleg I. Utesov}
\email{utiosov@gmail.com}
\affiliation{Department of Physics, Korea Advanced Institute of Science and Technology, Daejeon 34141, Republic of Korea}

\author{Kevin Allen}
\affiliation{Department of Physics and Astronomy, Rice University, Houston, Texas 77005, USA}
\affiliation{Rice Center for Quantum Materials, Rice University, Houston, Texas 77005, USA}

\author{Robert Cubitt}
\affiliation{Institut Laue–Langevin, 71 avenue des Martyrs, CS 20156, Grenoble, 38042 Cedex 9, France}

\author{Nina-Juliane Steinke}
\affiliation{Institut Laue–Langevin, 71 avenue des Martyrs, CS 20156, Grenoble, 38042 Cedex 9, France}

\author{Priya R. Baral}
\affiliation{Department of Applied Physics and Quantum-Phase Electronics Center (QPEC), The University of Tokyo, Bunkyo-ku, Tokyo 113-8656, Japan}
\affiliation{Laboratory for Quantum Magnetism, Institute of Physics, \'Ecole Polytechnique F\'ed\'erale de Lausanne (EPFL), CH-1015 Lausanne, Switzerland}

\author{Chen Luo}
\affiliation{Helmholtz-Zentrum Berlin f\"ur Materialien und Energie GmbH, D-12489 Berlin, Germany}

\author{Florin Radu}
\affiliation{Helmholtz-Zentrum Berlin f\"ur Materialien und Energie GmbH, D-12489 Berlin, Germany}

\author{Kyoung-Min Kim}
\affiliation{Asia Pacific Center for Theoretical Physics, Pohang, Gyeongbuk 37673, Republic of Korea}
\affiliation{Department of Physics, Pohang University of Science and Technology, Pohang, Gyeongbuk 37673, Republic of Korea}

\author{Emilia Morosan}
\affiliation{Department of Physics and Astronomy, Rice University, Houston, Texas 77005, USA}
\affiliation{Rice Center for Quantum Materials, Rice University, Houston, Texas 77005, USA}

\author{Se Kwon Kim}
\affiliation{Department of Physics, Korea Advanced Institute of Science and Technology, Daejeon 34141, Republic of Korea}
\affiliation{Graduate School of Quantum Science and Technology, Korea Advanced Institute of Science and Technology, Daejeon 34141, Republic of Korea}
\affiliation{Department of Physics and Astronomy, Texas A\&M University, College Station, Texas 77843, USA}
\affiliation{Department of Physics, University of Texas at Austin, Austin, Texas 78712, USA}

\date{\today}

\begin{abstract}

Complex noncollinear magnetic textures offer promising opportunities for next-generation spintronics, where stabilization and control of distinct magnetic states are essential. Here, small-angle neutron scattering and theoretical calculations are combined to investigate the centrosymmetric tetragonal antiferromagnet EuGa$_2$Al$_2$. Several competing double-$Q$ magnetic states are identified, including a vortex lattice, chiral stripes, and a conical-cycloid/spin-density-wave state. Unlike related rare-earth magnets hosting skyrmion lattices, EuGa$_2$Al$_2$ stabilizes a diverse range of unconventional spin textures governed by magnetic anisotropy and competing interactions. The stability of these states is closely linked to their collective excitation spectra, with an instability of vortex-lattice phason modes driving the transition toward the conical-cycloid/spin-density-wave state. These findings establish a connection between magnetic anisotropy, collective excitations, and the stability of competing magnetic textures in centrosymmetric materials, providing a potential route toward reconfigurable spintronic functionalities based on noncollinear magnetic order.

\end{abstract}

\maketitle

\section{Introduction}
Magnetic skyrmions are topologically nontrivial, noncoplanar spin textures that attract considerable interest for fundamental physics and spintronics applications \cite{bogdanov1989,bogdanov1994,muhlbauer2009,fert2017}. While skyrmions in noncentrosymmetric magnets are typically stabilized by the Dzyaloshinskii--Moriya interaction (DMI), their formation in centrosymmetric materials relies on alternative mechanisms, including frustrated exchange, higher-order Ruderman--Kittel--Kasuya--Yosida (RKKY) interactions, and magnetic dipolar interactions \cite{okubo2012,leonov2015,hayami2021noncop,utesov2021tetragonal}. Moreover, so-called multiple-$Q$ magnetic structures, e.g., skyrmion lattices~\cite{kurumaji2019SkL,khanh2020} or chiral-stripe orders~\cite{khanh2022,wood2023double}, offer new possibilities to control and utilize emergent fields, implying enhanced functionality. 

\begin{figure*}
\includegraphics[width=16cm]{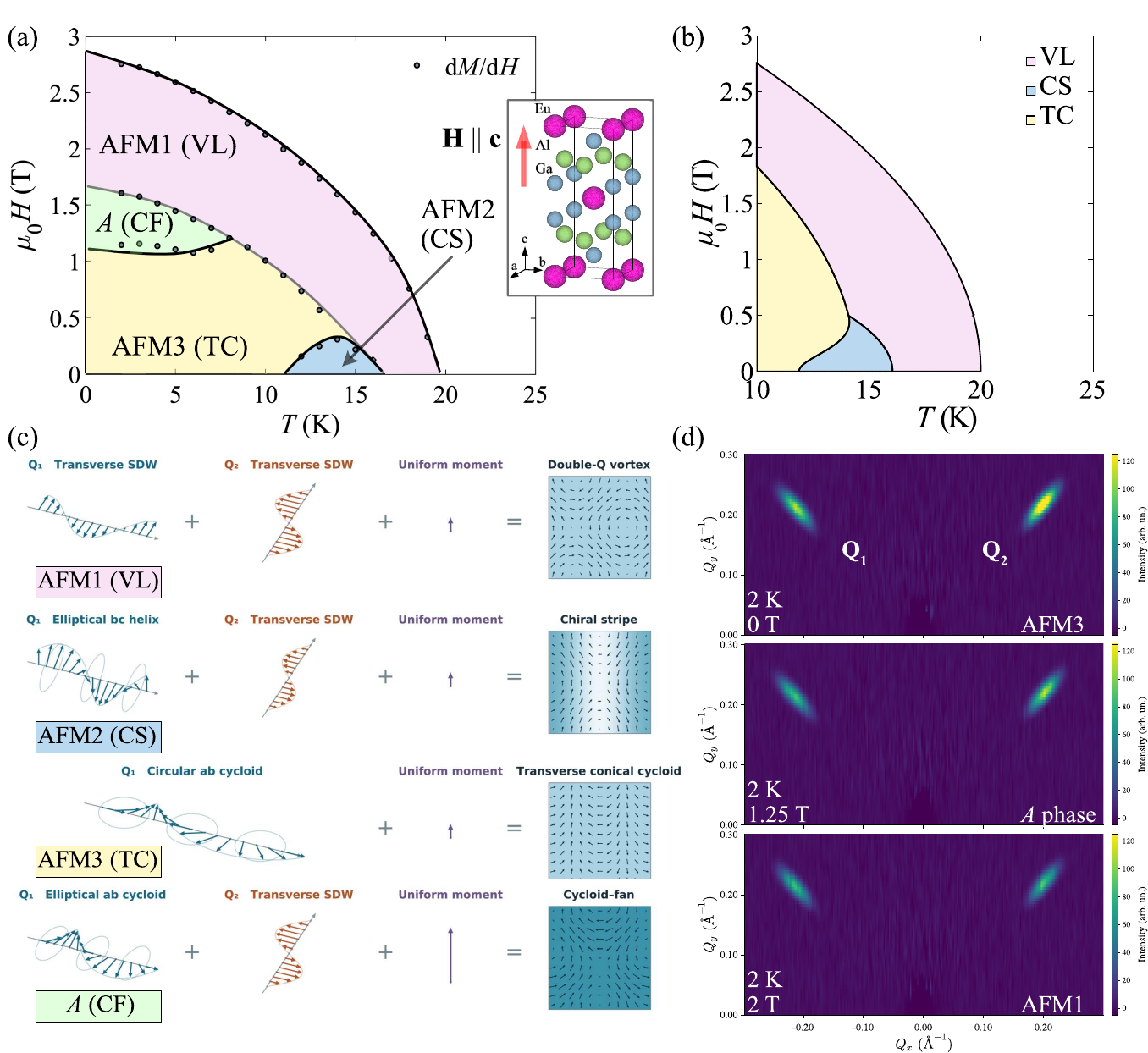}
\caption{(a) Magnetic phase diagram of \EGA~determined from magnetization ($\mathrm{d}M/\mathrm{d}H$) measurements, replotted from the original data of Ref.~\cite{moya2022incommensurate}. The inset shows the crystal structure of \EGA. Apart from paramagnetic/field-polarized states, we distinguish four magnetic structures: (i) double-$Q$ vortex lattice (VL), (ii) double-$Q$ chiral stripe (CS) structure, (iii) single-$Q$ transverse conical cycloid (TC), and (iv) double-$Q$ superposition of cycloid and spin-density wave (cycloid-fan, CF). (b) High-temperature part of the magnetic phase diagram calculated within mean-field theory, allowing us to discuss three phases out of four. Complementary low-temperature analysis reveals the CF phase as well (see Fig.~\ref{fig4}). (c) Schematic representations of the spin textures in the four magnetic phases identified through neutron scattering and theoretical calculations. (d) SANS patterns recorded at $2\,\mathrm{K}$ in magnetic fields of $0\,\mathrm{T}$, $1.25\,\mathrm{T}$ and $2\,\mathrm{T}$. Magnetic satellite reflections at $\mathbf{Q}_1$ and $\mathbf{Q}_2$ are aligned along the [100] and [010] crystallographic directions, respectively.}
\label{fig_sans1}
\end{figure*}

Centrosymmetric skyrmion hosts have been identified primarily among Gd-based intermetallics, including Gd$_2$PdSi$_3$ \cite{kurumaji2019SkL}, Gd$_3$Ru$_4$Al$_{12}$ \cite{hirschberger2019skyrmion}, and GdRu$_2$Si$_2$ \cite{khanh2020,khanh2022}. More recently, square and rhombic skyrmion lattices (SkLs) were discovered in centrosymmetric EuAl$_4$ \cite{shang2025experimental,takagi2022square}, while the polar magnet EuNiGe$_3$ was found to host distinct hybrid SkL phases \cite{singh2023transition,matsumura2024helicity}. Beyond their rich magnetic phase diagrams, incommensurate $4f$ magnets exhibit unconventional electronic transport phenomena arising from the coupling between conduction electrons and modulated magnetic moments. Notable examples include the topological Hall effect (THE) in Gd$_2$PdSi$_3$ \cite{kurumaji2019SkL}, emergent inductance associated with current-driven spin helices in Gd$_3$Ru$_4$Al$_{12}$ \cite{yokouchi2020emergent,kurebayashi2021electromagnetic}, and strongly angle-dependent magnetoresistance linked to magnetic domain walls in CeAlGe \cite{suzuki2019singular}. These phenomena highlight the intimate interplay between magnetic order and itinerant electrons in rare-earth intermetallics.

In this context, we study \EGA, a member of the Eu(Ga$_{1-x}$Al$_x$)$_4$ family that crystallizes in the BaAl$_4$ type structure with the centrosymmetric tetragonal $I4/mmm$ space group \cite{moya2022incommensurate}. Members of this family exhibit nontrivial topology in both magnetic textures and electronic band structures \cite{lei2023weyl,moya2023real}. Because \EGA~is isostructural to EuAl$_4$, it is a strong candidate for developing multiple magnetic modulation vectors that can form a multi-$Q$ square skyrmion lattice. Its Eu$^{2+}$ local moments ($S=7/2$, see Supplementary Note 1) order antiferromagnetically below the N\'eel temperature $T_\mathrm{N} \sim 19.5$\,K (AFM1). Magnetization measurements with $\mathbf{H}\parallel c$ reveal two additional zero-field magnetic phases (AFM2 and AFM3) at $T_2\sim15$\,K and $T_3\sim11$\,K (Fig. \ref{fig_sans1}a) \cite{moya2022incommensurate}. Additionally, a charge-density wave (CDW) modulated along the $c$ direction appears below $T^*=51$\,K \cite{vibhakar2023competing}.

Earlier neutron diffraction measurements assigned the AFM1 and AFM3 phases to noncollinear spin configurations with incommensurate propagation wave vectors \cite{moya2022incommensurate}. Below $T_\mathrm{N}$, magnetic satellites emerge with an incommensurate wave vector $Q \approx (0.2, 0, 0)$ r.l.u., reflecting a modulated spin structure propagating along the $a^*$ axis. When applying a magnetic field along the $c$ axis, there is a phase transition from AFM3 to AFM1 via an intermediate $A$ phase. This phase exhibits an enhanced anomalous Hall effect (AHE), which has been attributed to a real-space topological spin texture. However, the THE signal assigned to the $A$ phase is wider than the $A$ phase boundaries measured by other means, and its topological origin remains speculative.

High-resolution resonant elastic X-ray scattering (REXS) paired with neutron powder diffraction recently led to a substantial revision of this model for \EGA\cite{vibhakar2023competing}. Rather than following the helical-to-cycloidal sequence suggested by early single-crystal diffraction, REXS data show that zero-field magnetic order first develops as a spin-density wave (SDW) with moments perpendicular to the propagation vector below $T_\mathrm{N}$, then condenses into an $ab$-plane cycloid below $\sim 15$\,K. The onset of magnetic order coincides with a partial drop in CDW intensity, signaling direct coupling between localized Eu $4f$ moments and the itinerant electrons driving the charge order. The CDW itself breaks the four-fold rotational symmetry of the $I4/mmm$ structure, lowering local crystal symmetry and potentially allowing local DMI-like exchange even though the bulk average structure remains centrosymmetric. A parallel REXS study on the CDW-free neighbor EuGa$_{2.4}$Al$_{1.6}$ similarly revealed a high-temperature transverse SDW that transforms into a noncollinear helical ground state, alongside a coexistence region where propagation vector splitting produces an elliptically modulated helix \cite{littlehales2024spin}. These findings place \EGA~at a delicate crossover point on the Eu(Ga$_{1-x}$Al$_x$)$_4$ phase diagram between CDW-assisted and CDW-free magnetism, though the real-space nature of the noncoplanar texture inferred from the topological Hall response in the $A$ phase remains to be directly confirmed.

Small-angle neutron scattering (SANS) provides direct, bulk-sensitive access to the reciprocal-space signatures of long-wavelength magnetic modulations \cite{muhlbauer2019magnetic}. This approach was successfully applied to EuAl$_4$, where SANS combined with REXS uncovered square and rhombic SkL phases along with their domain populations \cite{takagi2022square}. A recent SANS study on the broader Eu(Ga$_{1-x}$Al$_x$)$_4$ series also identified a square-skyrmion-lattice peak in the $x=0.9$ composition matching the one in EuAl$_4$, but revealed that this reciprocal-space signature does not overlap with the field range of the peak topological Hall response \cite{neubauer2025correlation}. It remains unknown whether a similar magnetic superstructure forms in \EGA~($x=0.5$), where the CDW is strongest and the ground-state spin structure was recently re-evaluated. To address this question, we present a SANS study of \EGA~across its zero-field and field-induced magnetic phases. Our goal is to determine the periodicity, symmetry, and domain population of the magnetic modulation vectors, rotation planes of the magnetic moments, and to directly test whether the enhanced topological Hall signal correlates with a real-space skyrmion lattice.

Using polarized and unpolarized neutron scattering accompanied by analytic theory and numerical calculations, we unambiguously identified magnetic structures of all four phases (Figs. \ref{fig_sans1}b,c). Notably, besides single-$Q$ transverse cycloid (TC) stabilized for low temperatures and weak fields, we argue that other phases are of double-$Q$ nature. In particular, we show that the AFM1 phase should be a vortex lattice (VL) whose instabilities give rise to the chiral stripe (CS) AFM2 and hybrid conical-fan (CF) $A$ phase. The subtle competition between various magnetic structures is caused by an interplay of magnetic frustration, complex anisotropy, and Zeeman energy. It implies enhanced functionality of \EGA, making it a promising material platform for future research and applications.

\section{Results and Discussion}

\subsection{Magnetic structures in zero field}

To characterize the magnetic structures in the AFM1, AFM2, and AFM3 phases, SANS measurements were performed during zero-field warming (ZFW) from $2\,\mathrm{K}$ to $23\,\mathrm{K}$ (Fig.~\ref{fig_sans1}). At the base temperature of $2\,\mathrm{K}$, following zero-field cooling (ZFC), incommensurate magnetic satellite reflections at $\mathbf{Q}_1=(Q,0,0)$ and $\mathbf{Q}_2=(0,Q,0)$ are observed along the crystallographic axes in the basal plane (Fig.~\ref{fig_sans1}d), in excellent agreement with previous neutron diffraction and REXS studies \cite{moya2022incommensurate,vibhakar2023competing}. The magnitude of the propagation vector, $Q=0.283(1)\,\text{\AA}^{-1}$, corresponds to a magnetic modulation period of approximately $2.2\,\mathrm{nm}$.

\begin{figure*}
\includegraphics[width=13cm]{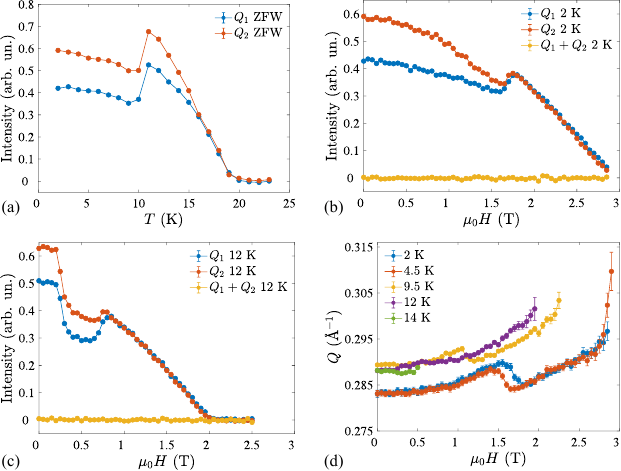}
\caption{(a) Temperature dependence of the integrated intensities of the $\mathbf{Q}_1$ and $\mathbf{Q}_2$ SANS reflections during zero-field warming (ZFW). (b,c) Magnetic-field dependence of the integrated intensities of the $\mathbf{Q}_1$, $\mathbf{Q}_2$, and higher-order $\mathbf{Q}_1+\mathbf{Q}_2$ reflections at (b) $2\,\mathrm{K}$ and (c) $12\,\mathrm{K}$. The higher-order scattering intensity (yellow symbols) remains indistinguishable from zero within experimental uncertainty, consistent with Ref.~\cite{moya2022incommensurate}. (d) Magnetic-field dependence of the propagation-vector magnitude, $Q$, at different temperatures. The nonmonotonic anomaly between approximately $1$ and $2\,\mathrm{T}$ is associated with the $A$ phase.}
\label{fig_sans2}
\end{figure*}

The integrated intensities of the $\mathbf{Q}_1$ and $\mathbf{Q}_2$ reflections exhibit a pronounced imbalance in the AFM3 and AFM2 phases, but become nearly equal upon entering the AFM1 phase, either during ZFW or upon increasing the magnetic field (Figs.~\ref{fig_sans1}d,e and \ref{fig_sans2}a). The magnitude of $Q$, which has been associated with Fermi-surface nesting \cite{arai2026robust,arai2026origin}, exhibits only a weak temperature dependence, decreasing from $0.283(1)\,\text{\AA}^{-1}$ at $2\,\mathrm{K}$ to $0.273(4)\,\text{\AA}^{-1}$ at $19\,\mathrm{K}$ (Fig.~\ref{fig_sans2}d).

\subsection{Field-induced phases}

Field-dependent SANS measurements were performed at $2$, $4.5$, $9.5$, $12$, and $14\,\mathrm{K}$ (Fig.~\ref{fig_sans2} and Supplementary Note 2), covering the magnetic phases across the $H$--$T$ phase diagram, including the $A$ phase, previously proposed to host a skyrmion lattice. Notably, no change in the rotational symmetry of the SANS patterns is observed throughout these field sweeps. This behavior is consistent with previous SANS measurements in \EGA~\cite{moya2022incommensurate} but contrasts with other Eu-based skyrmion hosts, including EuAl$_4$ \cite{takagi2022square} and EuNiGe$_3$ \cite{singh2023transition,matsumura2024helicity}, where field-induced skyrmion lattices exhibit propagation vectors distinct from those of zero-field helical or cycloidal states.

Nevertheless, several characteristic features emerge from the field-dependent measurements. At zero field, the integrated intensities of the $\mathbf{Q}_1$ and $\mathbf{Q}_2$ reflections exhibit a pronounced imbalance in the AFM3 and AFM2 phases. In contrast, the two intensities become nearly equal upon entering the AFM1 phase (Fig.~\ref{fig_sans2}b,c). This behavior is consistent with a transition from a single-$Q$ state with unequal domain populations in the AFM3 phase toward a double-$Q$ state in the AFM1 phase, mediated through the intermediate AFM2 phase. Although the equality of the satellite intensities alone cannot distinguish a coherent double-$Q$ state from equally populated single-$Q$ domains, the interpretation is further supported by the theoretical analysis presented below.

The total integrated SANS intensity exhibits no pronounced anomaly within the $A$-phase region. However, the magnitude of the propagation vector, $Q(H)$, displays a nonmonotonic field dependence, with a characteristic maximum within the field and the temperature range associated with the $A$ phase (Fig.~\ref{fig_sans2}d).

Note that we do not see the higher harmonic reflection $\m{Q}_1+\m{Q}_2$ in all phases, and the $A$-phase in particular. This reflection is typical for double-$Q$ skyrmion lattices, where its intensity is about one order of magnitude weaker than the intensity of the principal $\m{Q}_{1,2}$ peaks~\cite{khanh2020,hayami2021square}. According to our data, the corresponding signal is $\lesssim 1 \%$, which is an important argument on why the ``$A$-phase'' is not a skyrmion lattice.

\begin{figure*}
\includegraphics[width=16cm]{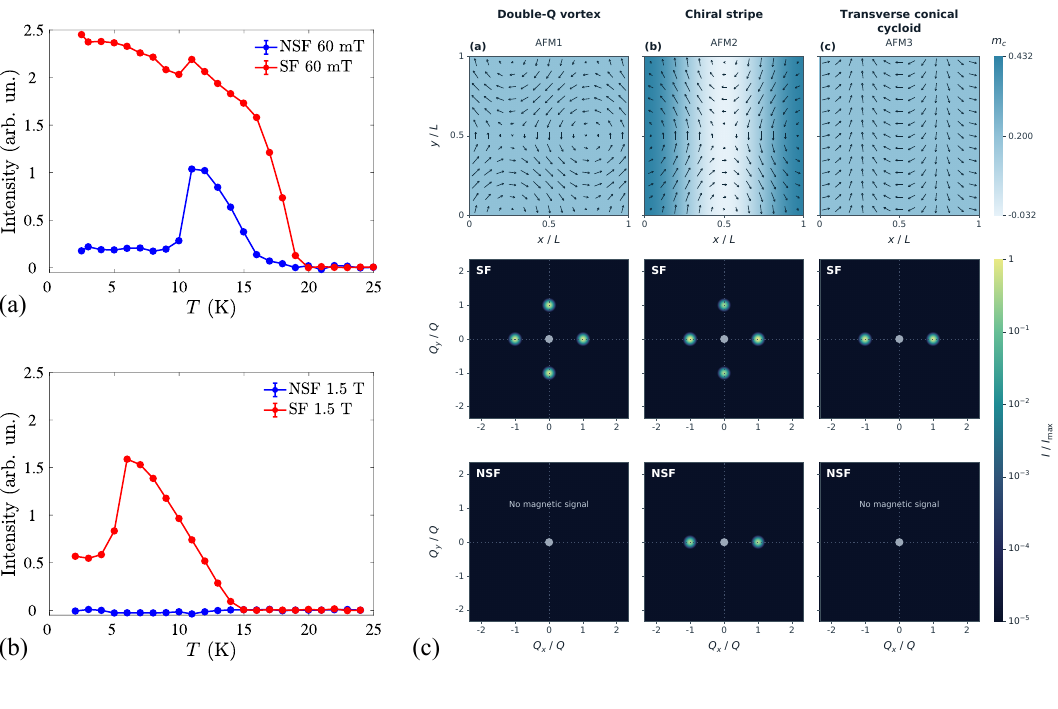}
\caption{Temperature dependence of the spin-flip (SF) and non-spin-flip (NSF) PolSANS intensities of the $\mathbf{Q}_2$ reflection during field warming in (a) a guide field of $60\,\mathrm{mT}$ and (b) an applied field of $1.5\,\mathrm{T}$. (c) Simulated PolSANS patterns for the vortex-lattice (VL), chiral-stripe (CS), and TC magnetic textures.}
\label{fig_sans3}
\end{figure*}

\subsection{Spin configurations revealed by polarized SANS}

Polarized SANS (PolSANS) measurements were performed upon warming from $2\,\mathrm{K}$ to $20\,\mathrm{K}$ in a guide field of $60\,\mathrm{mT}$ applied along the crystallographic $c$ axis to maintain neutron polarization. The spin-flip (SF) and non-spin-flip (NSF) scattering intensities of the $\mathbf{Q}_2$ reflection were separated using a polarized $^3\mathrm{He}$ neutron spin-filter cell. Similar PolSANS configurations have previously been employed to distinguish N\'eel-type cycloidal and skyrmion modulations in VOSe$_2$O$_5$ \cite{kurumaji2017neel,kurumaji2021direct} and magnetic multilayers \cite{ukleev2024observation}, as well as Bloch-type magnetic textures in EuAl$_4$ \cite{takagi2022square}.

In the present geometry, the incident neutron polarization $\mathbf{P}_0$ is parallel to the incident wavevector $\mathbf{k}_i$ and the crystal $c$ axis ($\mathbf{P}_0 \parallel \mathbf{k}_i \parallel \mathbf{c}$), while $\mathbf{Q}_2$ lies along the $b$ axis. Consequently, the SF channel probes the in-plane magnetic Fourier component perpendicular to $\mathbf{Q}_2$, whereas the NSF channel is sensitive to the out-of-plane component along the $c$ axis.

At low temperatures within the AFM3 phase, the NSF intensity vanishes within experimental uncertainty, with nearly all magnetic scattering appearing in the SF channel. This observation indicates that the modulated magnetic moments are confined predominantly to the basal $ab$-plane, consistent with either an in-plane cycloid or a SDW. These configurations cannot be distinguished within the present scattering geometry. In contrast, an ideal circular Bloch-type helix with moments rotating in the $ac$-plane would produce contributions to both SF and NSF channels, while a N\'eel-type cycloid in the $bc$-plane would predominantly contribute to NSF scattering \cite{takagi2022square,kurumaji2021direct,ukleev2024observation}. The observed polarization dependence is therefore consistent with the in-plane magnetic order previously identified by REXS \cite{vibhakar2023competing}.

A distinct change in the polarization dependence occurs within the AFM2 phase. Between approximately $10$ and $15\,\mathrm{K}$, a finite NSF component emerges, reaching up to $30\%$ of the total PolSANS intensity. This contribution provides direct evidence for a finite out-of-plane component of the modulated magnetic moments, indicating a departure from the purely basal-plane spin configuration observed in the neighboring phases. The development of this additional magnetic component may also contribute to the enhancement of the unpolarized SANS intensity upon entering the AFM2 phase (Fig.~\ref{fig_sans2}a).

Upon warming above approximately $15\,\mathrm{K}$ into the AFM1 phase, the NSF intensity disappears, indicating that the modulated magnetic moments return to the basal plane. This predominantly in-plane spin configuration persists throughout the AFM1 phase up to the transition into the paramagnetic state.

\subsection{Model Hamiltonian and magnetic structures}

In our theoretical analysis, we consider a minimal model of an anisotropic frustrated antiferromagnet on a simple square lattice, which can be viewed as a projection of the \EGA~lattice onto the basal plane. The model includes Heisenberg and anisotropic exchange, and a Zeeman term. In reciprocal space, the Hamiltonian reads
\be \label{Hmodel}
   \mathcal{H} &=& -\frac12 \sum_\mathbf{q} J_\mathbf{q} \left(\mathbf{S}_\mathbf{q} \cdot \mathbf{S}_{-\mathbf{q}}\right) - \sqrt{N} \m{h} \cdot \m{S}_\m{0}  \\ &&- \sum_\m{q} \left[ E_\m{q} (\hat{e}_\m{q} \cdot \m{S}_\m{q}) (\hat{e}_\m{q} \cdot \m{S}_{-\m{q}}) - F (\m{S}^z_\m{q}  \m{S}^z_{-\m{q}})\right]. \nn 
\ee
Here $J_\mathbf{q}$ is the exchange interaction Fourier transform, which has four symmetry-allowed maxima $J_{\pm \m{Q}_1} = J_{\pm \m{Q}_2} \equiv J_Q$, thus favoring modulated spin structures with periodicity $2 \pi/Q$. Next, $\m{h} || \m{c}$ measures external magnetic field in energy units $|\m{h}| = g \mu_B |\m{H}|$. Finally, the magnetic anisotropy includes compass anisotropy with $\hat{e} = \hat{z} \times \hat{q}$ and $E \equiv E_Q>0$, as well as a single-ion easy-plane term $\propto F>0$. Altogether, the anisotropy favors modulated spin structures with spins in the base $ab$-plane, in particular cycloids and transverse SDW.

To obtain magnetic structures emerging in model~\eqref{Hmodel}, we use high-$T$ mean-field calculations (cf. Refs.~\cite{utesov2021tetragonal,utesov2025thermodynamic}) and low-$T$ analysis at strong fields (cf. Refs.~\cite{Ueda2009, utesov2024magnons}) supported by numerical simulations. The mean-field analysis using a Landau-type free-energy functional (see Supplementary Note 4) reveals the phase diagram shown in Fig.~\ref{fig_sans1}b. Notably, vortex lattice and cycloid phases universally emerge there, but for the chiral stripe structure stabilization we need to satisfy the condition $F < 0.64 E$. Since it has an order parameter component along the hard $\m{c}$ axis, it emerges as an intermediate phase via a second-order phase transition from VL. Upon further cooling, it is substituted by the energetically favorable $ab$-cycloid via a discontinuous first-order phase transition.

\begin{figure}
    \centering
    \includegraphics[width=0.95\linewidth]{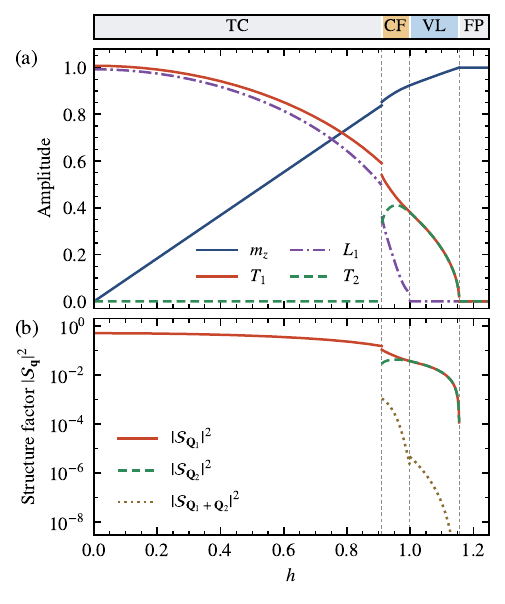}
    \caption{Classical spin relaxation simulations of model Hamiltonian~\eqref{Hmodel}. 
    (a) Sequence of phase transitions, magnetization $m_z$ and order parameters~\eqref{order} at zero temperature upon the magnetic field $\m{h} || \m{c}$ variation (cf. Fig.~\ref{fig_sans1}). (b) Structure factors for principal peaks in SANS experiments. Note that the typical structure factor for skyrmion lattices $\m{Q}_1 + \m{Q}_2$ is negligibly small in our analysis. }
    \label{fig4}
\end{figure}

At low temperatures, we attack the problem analytically starting from the field-polarized state. Then, due to the compass anisotropy, we identify an instability at the saturation field $h_\text{S} = S (J_Q - J_0 + 2E + 2F)$ that marks a transition to the vortex lattice phase. Analytical theory of VL low-energy magnon spectra (see Supplementary Note 6) reveals two gapless ``acoustic'' branches -- phason excitations -- and two gapped ``optical'' branches corresponding to vortex core rotation and deformation modes. Notably, under the condition $2 J_{\m{Q}_1 \pm \m{Q}_2} > J_Q + J_{2\m{Q}_{1,2}}$ for the exchange interaction, the phason mode softens at a certain field 
\be \label{hc}
  h_\textrm{C} = h_\textrm{S} - S E \frac{5 J_Q - 4 J_0 - J_{2\m{Q}_{1,2}}}{2 J_{\m{Q}_1 \pm \m{Q}_2} - J_Q - J_{2\m{Q}_{1,2}}},
\ee
which manifests a transition to a new double-$Q$ phase. Using real-space spin relaxation simulations of the model~\eqref{Hmodel} (by means of projected gradient descent with the Barzilai--Borwein step size~\cite{Barzilai1988}, which preserves the unit length of each spin, see, e.g., Refs.~\cite{Kim2023, Kim2023PRB, Kim2025} and Supplementary Note 7) to minimize its classical energy, we identify it as a superposition of a transverse conical cycloid and a SDW shown in Fig.~\ref{fig_sans1}c. We call it the cycloid-fan phase (CF). A crucial observation is that higher harmonics of the CF phase are weak, so their structure factors are several orders of magnitude smaller than the principal ones (see Fig.~\ref{fig4}). Finally, at an even weaker field, the first-order transition to the single-$Q$ transverse conical cycloid, the apparent ground state for $\m{H}=0$, occurs. 

The numerical findings are summarized in Fig.~\ref{fig4}.
Model~\eqref {Hmodel} faithfully describes experimentally observed sequences of phase transitions at high and low temperatures. The developed approaches can be further utilized for similar tetragonal frustrated antiferromagnets.

\section{Summary and Conclusion}

In summary, a combination of unpolarized and polarized small-angle neutron scattering, analytical theory, and numerical lattice simulations provides a comprehensive description of the competing magnetic orders in the centrosymmetric tetragonal antiferromagnet \EGA. Four distinct magnetic structures are identified across its temperature–field phase diagram. At low temperatures and weak magnetic fields, the AFM3 phase is characterized by a predominantly in-plane single-\(Q\) transverse cycloid. Upon warming, the intermediate AFM2 phase develops a finite out-of-plane modulation, consistent with a double-\(Q\) chiral stripe structure. At higher temperatures, the AFM1 phase is described by a vortex lattice formed by the superposition of two orthogonal transverse spin-density waves. Finally, the field-induced ($A$) phase is attributed to a hybrid conical-fan structure combining a transverse conical cycloid and a spin-density wave. Despite the presence of multiple competing magnetic textures, the scattering results do not provide evidence for a skyrmion lattice in \EGA, in contrast to closely related centrosymmetric rare-earth magnets. The previously reported topological Hall response may instead originate from non-skyrmionic mechanisms, including fluctuation-induced scalar spin chirality, as proposed for other magnets hosting fan-like and conical magnetic structures \cite{shiomi2012emergence,wang2021field,ghimire2020competing,roychowdhury2023interplay,roychowdhury2024giant,baral2025fluctuation}. Notably, a similar hump-like Hall anomaly has also been reported in the closely related EuGa$_4$ compound \cite{zhang2022giant}, which exhibits conventional A-type antiferromagnetic order in zero field. These observations suggest that anomalous Hall signatures in this family of materials do not necessarily imply the presence of static skyrmion textures and may reflect a more complex interplay between magnetic fluctuations, noncoplanar spin correlations, and electronic band topology~\cite{ohgata2026large}.

The theoretical analysis demonstrates that the competition between frustrated exchange interactions, magnetic anisotropy, and Zeeman energy governs the stability of these distinct magnetic states. In particular, the intermediate chiral stripe phase emerges from the competition between compass and easy-plane anisotropies. The calculated excitation spectrum of the vortex lattice contains two gapless phason branches and two gapped collective modes associated with vortex-core rotations and deformations. Under appropriate conditions, the softening of a phason mode signals an instability toward the hybrid conical-fan phase, establishing a connection between collective excitations and transitions between competing double-\(Q\) orders.

These findings demonstrate that frustrated centrosymmetric magnets can stabilize a rich variety of noncollinear  multiple-$Q$ magnetic textures without relying on the DMI. Beyond explaining the magnetic phase diagram of \EGA, the developed theoretical framework provides a basis for predicting competing magnetic orders and their field- and temperature-driven transitions in a broader class of frustrated tetragonal magnets. In particular, it establishes how the interplay between exchange frustration and magnetic anisotropy determines the stability of single- and double-\(Q\) states, while instabilities of collective excitations can drive transitions between distinct magnetic textures. The results also highlight the importance of distinguishing unconventional multiple-\(Q\) magnetic order from skyrmion lattices when interpreting anomalous electronic transport signatures. More broadly, this predictive framework offers guidelines for identifying and controlling noncollinear magnetic states in rare-earth intermetallics, with potential implications for reconfigurable spintronic functionalities.

\section{Experimental section}

\subsection{Samples}
Single crystals of \EGA~were synthesized by an Al-Ga self-flux method and characterized as described previously \cite{moya2022incommensurate}. The plate-like crystals with a thickness of 100\,$\mu$m were attached to an Al plate by GE varnish for transmission SANS measurements. 

\subsection{Small-angle neutron scattering}

SANS measurements on a \EGA~single crystal were performed using the D33 instrument at the Institut Laue-Langevin (ILL) \cite{dewhurst2016small}. The sample was mounted in a 3~T horizontal-field high-temperature superconducting (HTS) cryomagnet. The crystallographic $c$ axis and the applied magnetic field were parallel to the incident neutron beam, providing access to magnetic reflections in the $(hk0)$ plane. Unpolarized measurements used a neutron wavelength of $\lambda = 3.0$~\AA, a sample-to-detector distance of 2.43~m, and a collimation length of 5.30~m. The relative wavelength spread was $\Delta\lambda/\lambda = 15\%$. Scattered neutrons were recorded using the main detector and four side panels. All unpolarized SANS intensities were integrated over rocking scans spanning $\pm 6^\circ$, covering the magnetic reflections indexed as $(Q_1,0,0)$ and $(0,Q_2,0)$. At each rocking angle a SANS pattern was collected for 100\,s. The position of the undetected higher-harmonic peak $\mathbf{Q_1}+\mathbf{Q_2}$ was covered by the top side panel located at a distance of 1.44\,m. A full SANS pattern covered by all five detectors is shown in Fig. S2.

Polarized SANS measurements used a neutron wavelength of $\lambda = 3.5$~\AA, a sample-to-detector distance of 2.9~m, and the same collimation length and relative wavelength spread as the unpolarized measurements. The neutron polarization was parallel to the applied magnetic field, and the scattered-beam polarization was analyzed using a $^3$He spin-filter cell to separate the spin-flip and non-spin-flip scattering channels. The sample-to-detector distance was increased relative to the unpolarized configuration to accommodate the analyzer cell. The finite aperture of the cell restricted the measurements to the $(0,Q_2,0)$ reflection. A guide field of 60~mT was used to maintain the neutron polarization. The analyzing efficiency of the spin-filter cell was measured in the direct beam every 2~h, and the corresponding polarization corrections were applied to the data.

The unpolarized and polarized SANS data were analyzed using the GRASP software \cite{dewhurst2023graphical}.

\subsection{X-ray circular magnetic dichroism}

X-ray magnetic circular dichroism (XMCD) experiment was performed at the PM-2 VEKMAG endstation \cite{noll2016mechanics}  of the BESSY~II synchrotron (Berlin, Germany). A $c$-axis oriented \EGA~single sample was cleaved in vacuum in order to provide oxide-free crystal surface. Measurements were carried out using total-electron yield (TEY) detection method. X-ray absorption spectra (XAS) across Eu $M_{4,5}$ edges were measured in oppositely saturated magnetic states at $\mu_0 H = \pm3.5$~T applied along the $c$-axis, with 77\% circularly polarized soft X-ray beam. 

\subsection{Theoretical calculations}

The results shown in Fig.~\ref{fig_sans1}b were obtained using mean-field calculations for the free energy consisting of the Hamiltonian~\eqref{Hmodel} as a function of the thermally averaged $\m{s}_\m{q} \equiv \langle \m{S}_\m{q} \rangle $, and isotropic Landau terms $AT \sum_i s^2_i + B T_\text{N} \sum_i s^4_i$. The corresponding free energies of various spin structures are represented as quartic polynomials in the order parameter components and are minimized analytically, see Supplementary Note 4. For a particular phase diagram  Fig.~\ref{fig_sans1}b, we used  $J_Q \approx 3.59$~K, $J_0 \approx 2.44$~K, $E=0.13$~K, and $F=0.02$~K. 

To examine the field evolution of the ground state at zero temperature, we performed real-space spin relaxation simulations~\cite{Kim2023,Kim2023PRB,Kim2025}. They efficiently find energy minima while exactly preserving unit length of each spin, a constraint treated only approximately in our analytic theory.
We considered the magnetic Hamiltonian~\eqref{Hmodel} for classical unit spins $\mathbf S_j$ on an $L\times L \equiv N$ square lattice with periodic boundary conditions.  
To characterize the relaxed states, we use the magnetization $m_z=N^{-1}\sum_j S_j^z$ and the Fourier amplitudes of the spin modulation multiplied by 2 for convenience, $\mathbf a(\mathbf q)=(2/N)\sum_j\mathbf S_j e^{-i\mathbf q\cdot\mathbf R_j}$.

In particular, we design an exchange Hamiltonian with up to third nearest-neighbor interactions ($J_1$-$J_2$-$J_3$ model) designed to produce maxima of $J_\m{q}$ at points $\m{Q}_{1,2} = 2 \pi(Q,\pm Q)$ with $Q=1/6$ dictating system sizes $L$ divisible by 6. Our main probes are transverse and longitudinal in-plane order parameters
\be \label{order}
  T_1 = \left|\hat x^\prime\cdot\mathbf a(\mathbf Q_1)\right|, \,  
  T_2 = \left|\hat y^\prime\cdot\mathbf a(\mathbf Q_2)\right|, \, L_1=\left|\hat y^\prime \cdot\mathbf a(\mathbf Q_1)\right|,
\ee
with $\hat x^\prime=(\hat x-\hat y)/\sqrt2$ and $\hat y^\prime=(\hat x+\hat y)/\sqrt2$ the in-plane directions perpendicular to $\mathbf Q_1$ and $\mathbf Q_2$, respectively. Here $\mathbf Q_1$ denotes the modulation vector with the larger structure factor $|\m{S}_{\m{Q}_1}|^2$, and the longitudinal component at $\mathbf Q_2$ vanishes in all observed ground states (for any spin configuration we can make this true by a $90^\circ$ lattice rotation). For the results shown in Fig.~\ref{fig4}, we used parameters $J_1=1, J_2 = 10/37, J_3=17/37, E=0.0675, F=0.01$. The obtained sequence of phase transitions is in faithful agreement with the analytical predictions.

\subsection{Use of artificial intelligence}
ChatGPT (OpenAI, Astra) was used to assist in generating data visualization scripts and editing the manuscript text. All experimental and theoretical work, including data analysis and interpretation, was performed by the authors. All AI-generated content and code were critically reviewed, verified, and approved by the authors, who take full responsibility for the accuracy and integrity of the manuscript.

\section*{Acknowledgements}

SANS measurements at the D33 instrument (Institut Laue-Langevin) were performed as a part of the proposal 5-71-13 \cite{illdata}. We thank $^3$He group of the ILL and M. Bonnaud for technical support during the measurements. 
XMCD experiment was carried out the BESSY II synchrotron. We thank the Helmholtz-Zentrum Berlin f\"ur Materialien und Energie GmbH for the allocation of beamtime and technical support. We also thank R. Zehmke for technical support during the experiment.

We are grateful to M. Hirschberger, D.X. Nguyen, and J.S. White for valuable discussions. 

The authors acknowledge financial support for the VEKMAG project and for the PM2-VEKMAG beamline by the German Federal Ministry for Education and Research (BMBF 05K2010, 05K2013, 05K2016, 05K2019) and by HZB. F.R. acknowledges funding by the German Research Foundation via Project No. SPP2137/RA 3570. 
O.I.U. and S.K.K. were supported by Brain Pool Plus Program through the National Research Foundation of Korea funded by the Ministry of Science and ICT (2020H1D3A2A03099291), National Research Foundation of Korea (NRF) grant funded by the Korea government (MSIT) (RS-2026-25470048), and Creation of the quantum information science R\&D ecosystem (based on human resources) through the National Research Foundation of Korea (NRF) funded by the Korean government (Ministry of Science and ICT (MSIT)) (RS-2023-00256050). 
K.-M. K. was supported by an appointment to the JRG Program at the APCTP through the Science and Technology Promotion Fund and Lottery Fund of the Korean Government, the Korean Local Governments (Gyeongsangbuk-do Province and Pohang City), and the National Research Foundation of Korea (NRF) funded by the Korean government (Ministry of Science and ICT, MSIT) (No. RS-2026-25499525). P.R.B. acknowledges SNSF grants P500PT\_217697 and P5R5-2\_239356 for financial assistance.

\section*{Author contributions}

K.A. and E. M. prepared and characterized single crystals; V.U., R.C., N.-J.S., P.R.B. performed neutron scattering measurements; V.U., C.L., F.R. carried out x-ray spectroscopy measurements; V.U. analyzed experimental data, O.I.U., K.-M.K., S.K.K. developed the theory; V.U., O.I.U. wrote the manuscript; V.U., O.I.U., E.M., and S.K.K. jointly conceived the project.

\section*{Conflict of interest}
The authors declare no conflict of interest.

\section*{Data availability statement}
The data that support the findings of this study are available from the corresponding author upon reasonable request. Neutron scattering data is available from the ILL Data repository after the embargo period \cite{illdata}.

\bibliography{TAFbib}

\clearpage
\onecolumngrid
\section*{Supplementary Information}

\setcounter{figure}{0}
\setcounter{table}{0}
\setcounter{equation}{0}
\renewcommand{\thefigure}{S\arabic{figure}}
\renewcommand{\thetable}{S\arabic{table}}
\renewcommand{\theequation}{S\arabic{equation}}
\renewcommand{\thesubsection}{S\arabic{section}.\Alph{subsection}}
\renewcommand{\theHfigure}{supp.\arabic{figure}}
\renewcommand{\theHtable}{supp.\arabic{table}}
\renewcommand{\theHequation}{supp.\arabic{equation}}
\renewcommand{\theHsubsection}{supp.\arabic{section}.\arabic{subsection}}

\setcounter{section}{1}
\setcounter{subsection}{0}
\section*{Supplementary Note 1: X-ray absorption spectroscopy and circular magnetic dichroism}

\begin{figure}[!b]
\includegraphics[width=17cm]{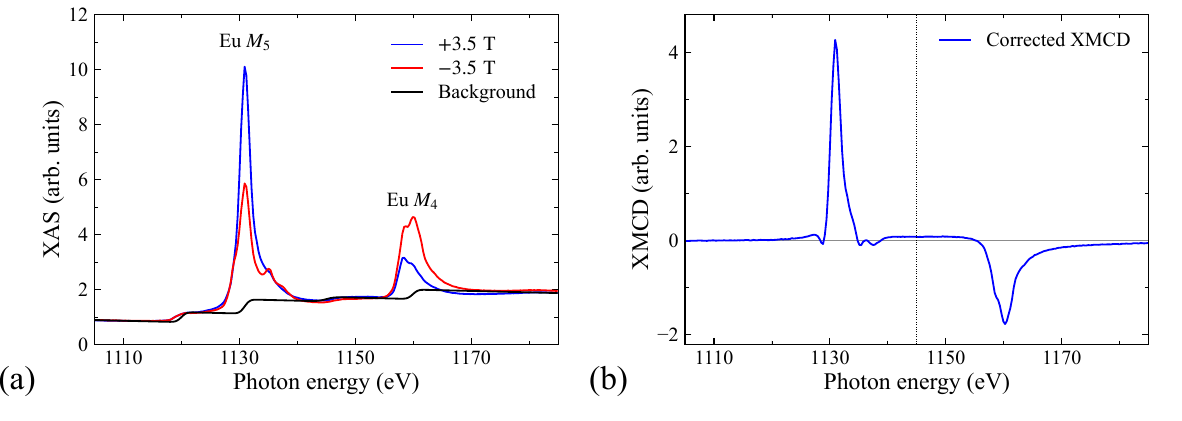}
\caption{(a) Eu $M_{4,5}$ XAS measured at $+3.5$ T (blue) and $-3.5$ T (red), together with the common fitted background (black). (b) Background corrected Eu XMCD at $\pm 3.5$,T, at fixed circular polarization. The dotted line marks the reference division between the $M_5$ and $M_4$ edge at 1145 eV used for the sum rules analysis. }
\label{FigS1}
\end{figure}

X-ray absorption spectra (XAS) measured using total electron yield (TEY) detection mode and corresponding X-ray magnetic circular dichroism (XMCD) data are shown in Fig. \ref{FigS1}. Details of the experimental setup are given in the Experimental section of the main text.
The spectra were measured at $\pm3.5$ T with the same polarization. Reversing the saturated magnetization at fixed helicity reverses its relative orientation to the helicity. 

In addition to strong XAS signal arising from Eu $M_{4,5}$ edges at 1130 eV and 1160 eV, small extra steps are observed at 1125 eV and 1145 eV. These steps correspond to Ga $L_{2,3}$ edges and don't show discernible XMCD in the present measurement. Field-reversed XAS and XMCD across the Eu $M_{4,5}$ edges were analyzed using the $3d\rightarrow4f$ sum rules. The contribution of Ga to the XAS signal was subtracted using a double step function (Fig. \ref{FigS1}a). Background corrected XMCD signal is shown in Fig. \ref{FigS1}b.  For the sum rules analysis the number of holes was fixed at $n_h=7$, and the degree of circular polarization was taken as $P_c=0.77$. The analysis results in $m_s=7.2(1),\mu_B/\mathrm{Eu}$ and $m_l=0.14(2),\mu_B/\mathrm{Eu}$. An apparent orbital moment exceeding the expected zero value of the pure $4f^7$ state should be interpreted in the context of the imperfect Ga background subtraction and systematic experimental uncertainties.

\setcounter{section}{2}
\setcounter{subsection}{0}
\section*{Supplementary Note 2: SANS intensities across the phase diagram}

\begin{figure}
\includegraphics[width=17cm]{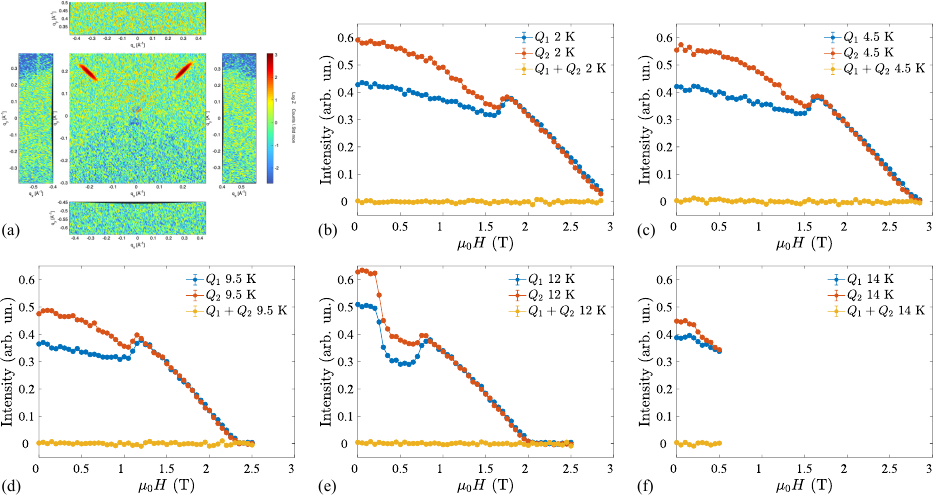}
\caption{(a) Integrated SANS pattern measured at zero field at temperature of 2\,K. The main SANS detector as well as four side panels are shown. Intensity of the putative $\mathbf{Q_1}+\mathbf{Q_2}$ peak was measured using the top panel. (b--f) Magnetic field dependence of the integrated SANS intensities of $\mathbf{Q_1}$, $\mathbf{Q_2}$, and higher-order $\mathbf{Q_1}+\mathbf{Q_2}$ peaks at different temperatures across the phase diagram. The intensity of the higher harmonic (yellow symbols) is zero within experimental error in all scans. Data points in panel (f) are truncated at 0.5\,T due to beamtime constraints.}
\label{figSI_sans}
\end{figure}

SANS intensities of $Q_1$ and $Q_2$ peaks measured at 2, 4.5, 9.5, 12, and 14\,K as a function of magnetic field are given in Fig. ~\ref{figSI_sans}. Each scan was collected on the field increase after zero-field cooling. Data at 14\,K is truncated at 0.5\,T due to the end of the beamtime.

\setcounter{section}{3}
\setcounter{subsection}{0}
\section*{Supplementary Note 3: theoretical model}

To address the experimental findings, we consider a minimal model on a square lattice with one spin per unit cell. The spin Hamiltonian consists of symmetric exchange, Zeeman term, and anisotropic exchange, 
\be \label{supp:Hmodel}
  \mathcal{H} = \mathcal{H}_\text{EX}  + \mathcal{H}_\text{Z} + \mathcal{H}_\text{AN}.
\ee 
The first two terms read
\be
 \label{ex1}
  \mathcal{H}_\text{EX} &=& -\frac12 \sum_{i,j} J_{ij} \left(\mathbf{S}_i \cdot \mathbf{S}_j\right), \quad \mathcal{H}_\text{Z} = -\m{h} \cdot \sum_i \m{S}_i.
\ee
After the Fourier transform 
\be
  \m{S}_j = \frac{1}{\sqrt{N}} \sum_\m{q} \m{S}_\m{q} e^{i \m{q} \cdot \m{R}_j},
\ee
they are given by
\begin{eqnarray}
  \label{ex2}
  \mathcal{H}_\text{EX} &=& -\frac12 \sum_\mathbf{q} J_\mathbf{q} \left(\mathbf{S}_\mathbf{q} \cdot \mathbf{S}_{-\mathbf{q}}\right), \quad \mathcal{H}_\text{Z} = - \sqrt{N} \m{h} \cdot \m{S}_\m{0},
\end{eqnarray}
where $N$ is the number of unit cells in the lattice.
Fourier transform of the exchange interaction $J_\m{q}$ is a key player in the theory. It determines the zoo of possible spin structures. We assume that it has four equivalent maxima $J_Q$ at $\pm \m{Q}_{1,2}= \pm (Q,0,0), (0,Q,0)$, where $Q$ is an incommensurate wavenumber [the theory applies for the case of maxima rotated by $45^\circ$, i.e., $\pm \m{Q}_{1,2}= \pm Q(1,1,0), Q(1,-1,0)$ as well]. We also restrict our analysis to magnetic fields along the high-symmetry $c$ axis.

Now we can specify the momentum-dependent anisotropic exchange. We want it to favor cycloids with spins rotating in the $(a,b)$ plane. Moreover, the directions parallel and perpendicular to $\m{Q}_{1,2}$ should be distinguished; otherwise, in the magnetic field along the $c$ axis, the only observable phase would be the transverse conical cycloid. Hence, our choice is
\be \label{Han}
  \mathcal{H}_\text{AN} = - \sum_\m{q} \left[ E_\m{q} (\hat{e}_\m{q} \cdot \m{S}_\m{q}) (\hat{e}_\m{q} \cdot \m{S}_{-\m{q}}) - F (\m{S}^z_\m{q}  \m{S}^z_{-\m{q}})\right].
\ee
Here $\hat{e}_\m{q} = \hat{z} \times \hat{q}$ and the last term with $F>0$ makes the $c$ axis the hard direction for $\m{Q}_{1,2}$-modulated spin structures. Below, we mostly use particular value $E_{\m{Q}_{1,2}}  \equiv E$.

\setcounter{section}{4}
\setcounter{subsection}{0}
\section*{Supplementary Note 4: Phase diagram at high temperatures}

To obtain the high-temperature part of the phase diagram, we employ the well-established mean-field approach for modulated spin structures. We consider a free energy functional of the form~\cite{shiba1982dipole,gekht1984,sato1994neutron,Utesov2017,utesov2021tetragonal} 
\begin{eqnarray}
\label{Free1}
  \mathcal{F} &=& - \sum_\mathbf{q} \mathcal{H}^{\alpha\beta}_\mathbf{q} s^\alpha_\mathbf{q} s^\beta_{-\mathbf{q}} - \sqrt{N} \mathbf{h} \cdot \mathbf{s}_{\bf 0} + A T \sum_i s^2_i  + B T_\textrm{N} \sum_i s^4_i,
\end{eqnarray}
where the average order parameter components $\m{s}_\m{q} = \langle \m{S}_\m{q} \rangle \ll S $ near the ordering temperature, $\alpha,\beta = x,y,z$, and the expansion parameters $A$ and $B$ are given by~\cite{gekht1984}
\begin{align}
  A &= \frac{3}{2S(S+1)}, \label{eq:si_A} \quad
  B = \frac{9[(2S+1)^4-1]}{20 (2S)^4(S+1)^4}.
\end{align}
For $S=7/2$, we have $A \approx 0.095$ and $B \approx 0.002$.

By combining various order parameter components $\m{s}_\m{q}$ with $\m{q} = \pm \m{Q}_{1,2}$ and $\m{q}=0$ uniform magnetization along the external field, we can discuss competition among many spin structures. For instance, in Ref.~\cite{utesov2025thermodynamic}, the case of anisotropy~\eqref{Han} favoring Bloch structures, i.e., $F<0$, was addressed. For in-plane easy axes, the main competitors are double-Q superposition of spin-density waves (vortex lattice, VL),  double-$Q$ superposition of helicoid and SDW (chiral stripe phase, CS), double-$Q$ superposition of two helicoids (skyrmion lattice, SkL), and single-$Q$ transverse conical helicoid (TC). In the present study, we focus on the case of the hard axis $\hat{c}$ ($F>0$) where (i) SkL is suppressed and (ii) we expect a single-$Q$ cycloid to be the ground state at low temperatures and weak fields along $\hat{c}$. 

We follow the approach developed in Refs.~\cite{utesov2021tetragonal,utesov2025thermodynamic} to analytically calculate free energies per spin $f=\mathcal{F}/N$~\eqref{Free1} of various structures. We introduce $\lambda_1 = J_Q/2+E$, $t= \lambda_1 - A T$, $b=B T_\text{N}$, $\lambda_0 = J_\m{0}/2-F$. The corresponding uniform susceptibility for $T \lesssim T_\text{N} = \lambda_1/A$ can be considered as constant,
\be
  \chi = \frac{1}{2(\lambda_1-\lambda_0)}, \quad s^z_\m{0} \equiv m = \chi h.
\ee
Next, penalties for order parameters along the middle and hard axes are determined by $\Lambda_1 = E$ and $\Lambda_2 = E + F$ parameters. Note that the uniform magnetization ``repels'' the order parameter components polarized along the $\hat{z}$ axis.

Our calculations can be illustrated using the double-$Q$ vortex lattice (VL) as an example.
The corresponding spin structure is defined as
\be \label{As2S}
  \m{s}_j &=& s (\hat{y} \cos{\m{Q}_1 \m{R}_j} + \hat{x} \sin{\m{Q}_2 \m{R}_j})/\sqrt{2} + \hat{z} m. 
\ee
The free energy function reads
\be
  f = - h m + (A T - \lambda_0) m^2 -\frac{t}{2}s^2+ \frac{b}{16}\left( 16 m^4 + 16 m^2 s^2 + 5 s^4 \right).
\ee
Plugging $m = \chi h$ into this expression, we obtain
\be
  s^2 = 4 t^\prime/5 b, \quad t^\prime \equiv t - 2 b \chi^2 h^2, 
\ee
and
\be \label{Af2S}
  f_\textrm{VL} = -\frac{(t^\prime)^2}{5 b} - \frac{\chi h^2}{2}, \, t^\prime>0.
\ee
Note that the condition $t^\prime = 0 \Leftrightarrow t = 2 b \chi^2 h^2$ determines the boundary between paramagnetic and ordered phases in the mean-field approach. Using the same technique, it can be shown that for a single-$Q$ SDW 
\be \label{Af1S}
  f_\textrm{SDW} = -\frac{(t^\prime)^2}{6 b} - \frac{\chi h^2}{2}, \, t^\prime>0.
\ee
Evidently $f_\textrm{VL} < f_\textrm{SDW}$ for all  $t^\prime>0 $.

Following the same lines, we derive the free energy of the transverse conical cycloid (TC):
\be \label{Af1Q}
  f_\textrm{TC} = -\frac{4(t^\prime)^2 - 4  \Lambda_1 t^\prime + 3 \Lambda_1^2}{16b} - \frac{\chi h^2}{2}, \, t^\prime>3 \Lambda_1 /2.
\ee
The corresponding spin structure reads, e.g.,
\be \label{As1Q}
  \m{s}_j &=& s \hat{y} \sin{\m{Q}_1 \m{R}_j} + p \hat{x} \cos{\m{Q}_1 \m{R}_j} + \hat{z} m, 
\ee
where
\be
  s^2 = (2 t^\prime +\Lambda_1)/4b, \quad p^2 = (2 t^\prime - 3 \Lambda_1)/4b.
\ee

Next, we observe that VL becomes unstable towards the formation of an additional component of the order parameter along $\hat{z}$. The corresponding spin structure reads
\be \label{AsCS}
  \m{s}_j = s \hat{y} \sin{\m{Q}_1 \m{R}_j} + p \hat{x}  \sin{\m{Q}_2 \m{R}_j} + \hat{z} (m + q \cos{\m{Q}_1 \m{R}_j}). 
\ee
is the so-called chiral stripe phase (the last term can have $\m{Q}_2$ modulation vector as well). Minimization yields
\be
  s^2 = (2t^\prime-\Lambda^\prime_2)/2b, \quad p^2 = \Lambda^\prime_2/b, \quad q^2=(2 t^\prime-5 \Lambda^\prime_2)/2b,
\ee
where we introduce the magnetic field-dependent $\Lambda^\prime_2 = \Lambda_2 + 4 b \chi^2 h^2$, measuring the penalty for the CS order to have a harmonic with $\hat{z}$ polarization. Apparently, the instability of the VL phase occurs at $t^\prime = 5 \Lambda^\prime_2/2$. The corresponding free energy is given by
\be \label{Af1Q1S}
  f_\textrm{CS} = -\frac{4(t^\prime)^2 - 4  \Lambda^\prime_2 t^\prime + 5 (\Lambda^\prime_2)^2}{16b} - \frac{\chi h^2}{2}, \, t^\prime>5 \Lambda^\prime_2 /2.
\ee

Note that in the case $\Lambda_2>\Lambda_1$ (middle axis along $\hat{z}$ or $F<0$ in the model~\eqref{Han}), at weak fields $f_\textrm{CS} < f_\textrm{TC}$ for $t>5 \Lambda_2/2$, i.e., at relatively low temperatures, chiral stripe order is stable. This case was considered in detail in Ref.~\cite{utesov2025thermodynamic}. Here the physics is opposite: TC always wins the competition with CS. However, CS can be an intermediate phase. For this, we note that a first-order transition between VL and TC occurs at $t^\prime= [(5 \pm \sqrt{10})/2] \Lambda_1 \approx 4.1 \Lambda_1$ (if it exists). So, to observe an intermediate CS phase, we need $4.1 \Lambda_1 > 5 \Lambda^\prime_2/2 \Leftrightarrow 1.64 \Lambda_1>\Lambda^\prime_2>\Lambda_1$. One sees that even if $\Lambda_2$ is within this range, the magnetic field quickly drives it away, destabilizing the CS phase. 

Finally, tedious analysis shows that other phases, e.g., skyrmion lattice, are unfavored by the anisotropy axes hierarchy. So, we can use Eqs.\eqref{Af2S},~\eqref{Af1Q}, and~\eqref{Af1Q1S} to plot the high-temperature part of the phase diagram.

To conclude, simple calculations show that at the ordering temperature $T_N = (J_Q/2+E)/A$, the double-$Q$ VL phase emerges. Upon cooling, it loses competition to TC.
However, if the condition $F < 0.64 E$ is satisfied, noncoplanar CS can be stabilized at the high-$T$ part of the phase diagram; see Fig.~\ref{fig_sans1}b of the main text. To draw it, we use the estimates $J_Q \approx 3.59$~K and $J_0 \approx 2.44$~K obtained from $T_\text{N} \approx 20$~K and the saturation field at low temperatures ($\mu_0 H_\text{S}\approx 3$~T), and anisotropy parameters $E=0.13$~K and $F=0.02$~K. 
Notably, one CS order-parameter component is polarized along the hard axis. Hence, upon cooling, CS is replaced by the single-$Q$ TC where spins rotate in the easy $(a,b)$ plane. 

\begin{figure}
    \centering
    \includegraphics[width=0.5\linewidth]{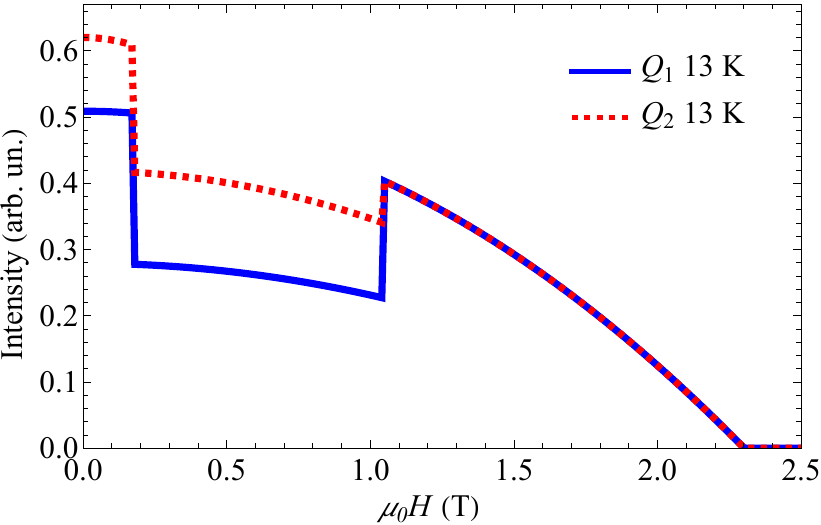}
    \caption{Scattering intensity as a function of magnetic field calculated in the framework of the mean-field approach for the temperature where CS$\leftrightarrow$TC$\leftrightarrow$VL$\leftrightarrow$FP sequence of phase transitions is realized, see Fig.~\ref{fig_sans1}b of the main text. To qualitatively reproduce Fig.~\ref{figSI_sans}e, here we assume the different $\m{Q}_1$ and $\m{Q}_2$ domains population.  }
    \label{figSI_sansMF}
\end{figure}

The mean-field approach can also be used to calculate transverse structure factors for elastic neutron scattering. For instance, the scattering intensity at $\m{Q}_1$ is proportional to $ |\m{S}_{\m{Q}_1} - \m{Q}_1 (\m{S}_{\m{Q}_1} \cdot \m{Q}_1)/(\m{Q}_1\cdot \m{Q}_1)|^2$. Our results are shown in Fig.~\ref{figSI_sansMF}. Note their remarkable similarity with the experimental data shown in Fig.~\ref{figSI_sans}e. Important points here are: (i) we assumed here domain in-equivalence for CS and TC, favoring $\m{Q}_2$ as a principle modulation vector in $60 \%$ of the sample volume (this can happen, e.g., due to disorder, sample shape, or strain), and a certain normalization factor for all the phases scattering intensities, (ii) a dip in the intensity corresponds to the TC phase, where one of the order-parameter components is polarized along the respective modulation vector, unlike the other spin structures, (iii) in the VL phase there is only a single domain hence the intensities are equal, and (iv) in the mean-field approach, we do not have any higher harmonics, so the $\m{Q}_1 + \m{Q}_2$ peak intensity is exactly zero and it is not plotted.

\setcounter{section}{5}
\setcounter{subsection}{0}
\section*{Supplementary Note 5: Isotropic model and magnon condensation}

Here we discuss the properties of our model without the anisotropic interactions ($E=F=0$) in strong magnetic fields. The corresponding technique is called magnon Bose-Einstein condensation (see, e.g., Refs.~\cite{batyev1984antiferrornagnet,Ueda2009}).

In strong enough magnetic fields along the tetragonal axis, all spins are aligned, and we can use the conventional Holstein-Primakoff spin-operator representation~\cite{Holstein1940}
\be
\label{spinrep1}
  S^z_j &=& S - a^\d_j a_j, \nn \\
  S^x_j &\simeq& \sqrt{\frac{S}{2}} \left( a_j + a^\d_j - \frac{a^\d_j a^\d_j a_j + a^\d_j a_j a_j }{4S} \right), \\
  S^y_j &\simeq& i \sqrt{\frac{S}{2}} \left( a^\d_j - a_j - \frac{a^\d_j a^\d_j a_j - a^\d_j a_j a_j }{4S} \right),\nn
\ee
suitable to derive the Hamiltonian up to quartic terms.
After Fourier transform, we obtain to the quartic order in Bose operators
\be \label{Ham1}
  \mathcal{H} &=& - \frac{J_\m{0}}{2}N S^2 - h N S + \sum_\m{q} \left[ S (J_\m{0} - J_\m{q}) + h \right] a^\d_\m{q} a_\m{q} + \frac{1}{8 N} \sum_{\m{q}_1 + \m{q}_2 = \m{q}_3 + \m{q}_4} J(\m{q}_1 ,\m{q}_2 ,\m{q}_3, \m{q}_4) a^\d_{\m{q}_1} a^\d_{\m{q}_2} a_{\m{q}_3} a_{\m{q}_4}. 
\ee
Here the interaction vertex is defined as
\be
  J(\m{q}_1 ,\m{q}_2 ,\m{q}_3, \m{q}_4) &=& J(\m{q}_1) + J(\m{q}_2) + J(\m{q}_3) + J(\m{q}_4) - J(\m{q}_1-\m{q}_3) -  J(\m{q}_1-\m{q}_4) -  J(\m{q}_2-\m{q}_3) -  J(\m{q}_2-\m{q}_4). 
\ee
In the limit $S \gg 1$, we do not need higher-order terms and vertex corrections to discuss ordered phases below the saturation field. The latter is defined through the instability of~\eqref{Ham1}, which occurs at $h_\textrm{S} = S (J_Q - J_0)$. For $h<h_\textrm{S}$, magnons condense at $\pm \m{Q}_{1,2}$ momenta.  

Formally, below the saturation field, we need to minimize the classical energy
\be \label{en1}
  \mathcal{E} &=& - \mu \left( \langle a^\d_{\m{Q}_1} \rangle \langle a_{\m{Q}_1} \rangle   + \m{Q}_1 \rightarrow -\m{Q}_1, \pm \m{Q}_2 \right) + \frac{J_Q - J_0}{2} \left( \langle a^\d_{\m{Q}_1} \rangle^2 \langle a_{\m{Q}_1} \rangle^2 + \m{Q}_1 \rightarrow -\m{Q}_1, \pm \m{Q}_2 \right) \nn \\
  && + (2 J_Q - J_0 - J_{2Q}) \left( \langle a^\d_{\m{Q}_1} \rangle \langle a^\d_{-\m{Q}_1} \rangle \langle a_{\m{Q}_1} \rangle \langle a_{-\m{Q}_1} \rangle + (\m{Q}_1,-\m{Q}_1) \rightarrow (\m{Q}_2,-\m{Q}_2) \right) \\
  \nn && + (2 J_Q - J_0 - J_{\pm}) \left( \langle a^\d_{\m{Q}_1} \rangle \langle a^\d_{\m{Q}_2} \rangle \langle a_{\m{Q}_1} \rangle \langle a_{\m{Q}_2} \rangle + \langle a^\d_{\m{Q}_1} \rangle \langle a^\d_{-\m{Q}_2} \rangle \langle a_{\m{Q}_1} \rangle \langle a_{-\m{Q}_2} \rangle+ \m{Q}_1 \rightarrow -\m{Q}_1   \right) \\
  \nn && + 2(J_Q - J_{\pm}) \left( \langle a^\d_{\m{Q}_1} \rangle \langle a^\d_{-\m{Q}_1} \rangle \langle a_{\m{Q}_2} \rangle \langle a_{-\m{Q}_2} \rangle + (\m{Q}_1,-\m{Q}_1) \leftrightarrow (\m{Q}_2,-\m{Q}_2) \right),
\ee
where $\mu = h_\textrm{S}-h$ is the chemical potential driving the condensation, $J_{2Q} = J_{\pm 2 \m{Q}_{1,2}}$, and $J_\pm = J_{\pm \m{Q}_1 \pm \m{Q}_2}$.

Next, we can consider several spin structures made out of spin-density waves or cycloids. Notation $\langle a_{\m{Q}_1} \rangle = \rho_{\m{Q}_1} e^{i\varphi_{\m{Q}_1}}$, $\langle a^\d_{\m{Q}_1} \rangle = \rho_{\m{Q}_1} e^{-i\varphi_{\m{Q}_1}}$, etc., is used below.

\subsection{Single-Q fan}

Single-$Q$ fan structure can be represented as, e.g., $\rho_{\m{Q}_1} = - \rho_{-\m{Q}_1} \equiv \rho/\sqrt{2}$ (here opposite signs can be understood as $\pi$ difference between the corresponding phase variables) and $\rho_{\m{Q}_2} = \rho_{-\m{Q}_2} = 0$. In real space, the in-plane component of the order parameter reads
\be
  \m{S}^\perp_j =  2 \hat{y} \sqrt{S} \rho  \sin{\m{Q}_1 \m{R}_j},
\ee
and 
\be
  \mathcal{E} = -\mu \rho^2 + \frac{3 J_Q - 2 J_0 - J_{2Q}}{4} \rho^4.
\ee
After minimization, we have
\be
  \rho^2=\frac{2 \mu}{3 J_Q - 2 J_0 - J_{2Q}}
\ee
and
\be
  \mathcal{E}_\textrm{FAN} = - \frac{\mu^2}{3 J_Q - 2 J_0 - J_{2Q}}.
\ee

\subsection{Double-Q vortex lattice}

For the superposition of fan structures, vortical phase (VL), we choose $\rho_{\m{Q}_1} = - \rho_{-\m{Q}_1} = \rho_{\m{Q}_2} = \rho_{-\m{Q}_2} \equiv \rho/2$. In real space, it corresponds to 
\be \label{Spin2S}
  \m{S}^\perp_j =  \sqrt{2 S} \rho  \left( \hat{x}   \cos{\m{Q}_2 \m{R}_j}  + \hat{y}   \sin{\m{Q}_1 \m{R}_j} \right).
\ee
Note that regardless of the phase choice, the last term of Eq.~\eqref{en1} favors the VL phase with perpendicular order parameters for $\m{Q}_1$ and $\m{Q}_2$.  The energy to be minimized reads
\be
  \mathcal{E} = -\mu \rho^2 + \frac{5 J_Q - 4 J_0 - J_{2Q}}{8} \rho^4,
\ee
so
\be \label{rho2S}
  \rho^2=\frac{4 \mu}{5 J_Q - 4 J_0 - J_{2Q}}
\ee
and 
\be \label{en2S}
  \mathcal{E}_\textrm{VL} = - \frac{2 \mu^2}{5 J_Q - 4 J_0 - J_{2Q}}.
\ee

\subsection{Transverse conical cycloid}

For this structure with broken mirror symmetry, we can choose, e.g., $\rho_{\m{Q}_1}=\rho$ and all other densities equal to zero. In real space, we have 
\be
  \m{S}^\perp_j =  \sqrt{2 S} \rho  \left( \hat{x}   \cos{\m{Q}_1 \m{R}_j} + \hat{y} \sin{\m{Q}_1 \m{R}_j} \right).
\ee
The energy to be minimized reads
\be
  \mathcal{E} = -\mu \rho^2 + \frac{J_Q - J_0 }{2} \rho^4,
\ee
so
\be
  \rho^2=\frac{\mu}{J_Q - J_0 }
\ee
and 
\be
  \mathcal{E}_\textsc{TC} = - \frac{\mu^2}{2(J_Q - J_0)}.
\ee

By looking at the derived energies above, we conclude that using only the frustration condition $J_Q>J_0, J_{2Q}$, we have the following relation $\mathcal{E}_\textrm{TC} < \mathcal{E}_\textrm{VL} < \mathcal{E}_\textrm{FAN} $ for $\mu>0 \Leftrightarrow h<h_\textrm{S}$. Hence, without the basal plane anisotropy~\eqref{Han}, transverse conical cycloid should be stable below $h_\textrm{S}$, and we need to have in-plane easy axes to discuss the VL ground state.

\setcounter{section}{6}
\setcounter{subsection}{0}
\section*{Supplementary Note 6: Vortex lattice at low temperatures}

Here we consider properties of the model at strong magnetic fields and low temperatures. As shown in Supplementary Note 5, in the isotropic model ($E=F=0$) we expect only a transverse conical cycloid to appear below the saturation field. 
However, when anisotropy~\eqref{Han} is accounted for, the physics is different. For instance, single-$Q$ cycloids are unstable towards transition to a single-$Q$ fan phase~\cite{utesov2021phase} near the saturation field.

\subsection{Field-polarized state instability}

As in the isotropic case, we need to examine the stability of the field-polarized phase. Note that we consider the $S \gg 1$ case, so the analysis is essentially classical. Let $\hat{q} = (\cos{\theta},\sin{\theta})$. Then,
\be \label{Han2}
  \mathcal{H}_\textrm{AN} &=&  S^2 F - \sum_\m{q} \Biggl[ S(E_\m{q}+2F) a^\d_\m{q} a_\m{q} + S E_\m{q} \cos{2\theta} \frac{a_\m{q} a_{-\m{q}} + a^\d_\m{q} a^\d_{-\m{q}}}{2} \Biggr] ,
\ee
where we used the Holstein-Primakoff representation of the spin operators via magnon operators $a^\d_\m{q},a_\m{q}$ [Eqs.~\eqref{spinrep1}]. Note that we are working in the limit of weak anisotropy, $E,F \ll J_Q-J_0$. So, higher-order terms in $\mathcal{H}_\textrm{AN}$, including more than two magnon operators, are negligible. 

By combining Eq.~\eqref{Han2} with the bilinear part from the exchange interaction and the Zeeman term [see Eq.~\eqref{Ham1}]
\be 
 \sum_\m{q} \left[ S (J_\m{0} - J_\m{q}) + h \right] a^\d_\m{q} a_\m{q},
\ee
we see that we need to check momenta $\pm \m{Q}_{1,2}$ and the corresponding quadratic form
\be
  \mathcal{H}_\textrm{eff} = \frac12 (a^\d_{\m{Q}_i}, a_{-\m{Q}_i}) \hat{M}_\pm  \left(
    \begin{array}{c}
      a_{\m{Q}_i} \\
      a^\d_{-\m{Q}_i} \\
    \end{array}
  \right),
\ee
for stability (for $i=1,2$ one should take $\hat{M}_+$ and $\hat{M}_-$, respectively).
Here
\be
  \hat{M}_\pm = \left(
  \begin{array}{cc}
    h +S E - h_\textrm{S}   & \mp S E \\
    \mp S E & h +S E - h_\textrm{S} \\
  \end{array}
  \right),   
\ee
where we introduce
\be \label{hs}
  h_\textrm{S} = S(J_Q - J_0 + 2 E +2 F),
\ee
which is the classical saturation field for our model since at $h<h_\textrm{S}$ one of the quadratic form eigenvalues becomes negative. The corresponding unstable modes are $\propto (1,\mp1)^T$ for $\m{Q}_{1,2}$. From the spin structure point of view, they mean emergent spin-density waves with polarizations $\parallel \hat{y}$ for $\m{Q}_1$ and   $\parallel \hat{x}$ for $\m{Q}_2$.

\subsection{Vortex lattice vs. single-$Q$ fan}

We saw that at $h=h_\textrm{S}$ the instability of the field-polarized phase occurs and, in principle, one can observe a single-$Q$ fan structure or a double-$Q$ vortex lattice. The former was considered in detail in Ref.~\cite{utesov2024magnons}. Its energy reads
\be \label{EFAN}
  \mathcal{E}_{\textrm{FAN}}=- h S - \frac{S^2}{2}(J_0 - 2 F) - \frac{(h_\textrm{S}-h)^2}{3 J_Q - 2 J_0 - J_{2Q}},
\ee
where $J_{2Q} \equiv J_{\pm 2 \m{Q}_{1,2}}$. It exists only for
\be
  h_\textrm{S} - S E \frac{3 J_Q - 2 J_0 - J_{2Q}}{J_Q-J_{2Q}} < h < h_\textrm{S}.
\ee
For yet weaker fields, the conical order is (meta)stable.

We take the double-$Q$ vortex lattice in the form:
\be \label{SpinVL}
  \m{S}_j &=&  \sqrt{2 S} \rho  \left( \hat{x}   \cos{\m{Q}_2 \m{R}_j}  + \hat{y}   \sin{\m{Q}_1 \m{R}_j} \right) + \hat{z} S \left[1 - \mathcal{O}(\rho^2) \right].
\ee
Note that for an incommensurate $Q$, we can get rid of two phase variables by a proper choice of the coordinate origin.
Later, they will be revived as Nambu-Goldstone phason excitations.

Next, we need to account for quartic nonlinearity, which saturates the instability; see Eq.~\eqref{en1}
Then, simple calculations yield [cf. Eqs.~\eqref{rho2S} and~\eqref{en2S}] VL order parameter
\be \label{rhoVL}
  \rho^2=\frac{4 (h_\textrm{S}-h)}{5 J_Q - 4 J_0 - J_{2Q}}
\ee
and energy
\be \label{EVL}
  \mathcal{E}_{\textrm{VL}}=- h S - \frac{S^2}{2}(J_0 - 2 F) - \frac{2(h_\textrm{S}-h)^2}{5 J_Q - 4 J_0 - J_{2Q}}.
\ee
These expressions are applicable for $\rho \ll 1$, and there are $\mathcal{O}(\rho^6)$ corrections to the energy which we do not take into account.
Evidently, $\mathcal{E}_\textrm{VL} - \mathcal{E}_\textrm{FAN} \propto J_{2Q} - J_Q < 0 $ and in our model vortex lattice always has lower energy than the fan phase. Note that parameter $F$ is irrelevant for this analysis and the same relation also holds if $F \leq 0$. 

\subsection{Vortex lattice magnon spectrum and its instability}
\label{SecMagnon}

As in Ref.~\cite{utesov2024magnons}, we can address the spectrum of elementary excitations for $h<h_\textrm{S}$ in the developed framework. After establishing the ground state, we make a shift in Bose operators $a^\d_\m{q},a_\m{q} \to \langle a^\d_\m{q}\rangle + a_\m{q}, \langle a_\m{q}\rangle + a_\m{q} $, where average values are nonzero for $\m{q} = \pm \m{Q}_{1,2}$ only and they are $\propto \rho \ll 1$. Next, our goal is to accurately consider the bilinear part of the Hamiltonian.  

To zero order in the anisotropy $E$ and $h_\textrm{S}-h$, we have a trivial result 
\be \label{mag0}
  \mathcal{H}^{(0)}_2 = \sum_\m{q} \ve_\m{q} a^\d_\m{q} a_\m{q}, \quad \ve_\m{q} = S(J_Q - J_\m{q}).
\ee
All other corrections are $\mathcal{O}(E,\rho^2)$. Hence, we can divide the spectrum into a low-energy part for $\m{q} \approx \pm \m{Q}_{1,2}$ for which $J_Q - J_\m{q} \sim E, h_\textrm{S}-h$, and a high-energy part for $\m{q}$ not too close to exchange interaction maxima. For the latter, the spectrum~\eqref{mag0} is a good approximation, whereas for the former a crucial role is played by umklapp terms. They lead to terms in the Hamiltonian which do not conserve momentum by $\pm \m{Q}_{1} \pm \m{Q}_2$ due to the incommensurate double-Q ground state (cf. Ref.~\cite{utesov2024magnons}). For instance, almost degenerate states near $\m{Q}_1$ and $\m{Q}_2$ are strongly hybridized due to $a^\d_{\m{Q}_1+\delta \m{q}} a_{\m{Q}_2+\delta \m{q}}$ umklapps, leading to novel types of excitations which are absent in the field-polarized phase.

The spectrum of low-energy elementary excitations can be derived by diagonalization of an $8 \times 8$ matrix corresponding to the Heisenberg equations of motion for the ``wave function'' 
\be \label{wf}
  \psi_{\delta \m{q}} &=& \bigl(a_{\m{Q}_1 + \delta \m{q}} ,a^\d_{-\m{Q}_1 - \delta \m{q} },a_{-\m{Q}_1 + \delta \m{q}}, a^\d_{\m{Q}_1 - \delta \m{q}},  a_{\m{Q}_2 + \delta \m{q}}, a^\d_{-\m{Q}_2 - \delta \m{q} },a_{-\m{Q}_2 + \delta \m{q}}, a^\d_{\m{Q}_2 - \delta \m{q}},\bigr)^T.
\ee
To discuss the low-energy part of the magnon spectrum in the vortex lattice phase, we need to accurately collect all bilinear terms $\propto E$ and $\rho^2 \propto h_\textrm{S} - h$. Among them, we can distinguish normal (conserving both number of particles and momentum), anomalous (conserving momentum only), and umklapp terms (not conserving momentum). Assuming $\delta \m{q} \ll 1$, we can neglect momentum dependence in terms $\propto E$ or $\rho^2$. The normal terms read (the coefficients are specified below)
\be
  \mathcal{H}^\textrm{n}_2 = \sum_{\delta \m{q}} \left[ C_x(\delta \m{q}) a^\d_{\m{Q}_1+\delta \m{q}} a_{\m{Q}_1+\delta \m{q}} + C_y(\delta \m{q}) a^\d_{\m{Q}_2+\delta \m{q}} a_{\m{Q}_2+\delta \m{q}} \right] + (\m{Q}_1,\m{Q}_2) \to (-\m{Q}_1,-\m{Q}_2).
\ee
For anomalous terms, we write 
\be
  \mathcal{H}^\textrm{a}_2 = \sum_{\delta \m{q}} B \frac{ a^\d_{\m{Q}_1+\delta \m{q}} a^\d_{-\m{Q}_1-\delta \m{q}} - a^\d_{\m{Q}_2+\delta \m{q}} a^\d_{-\m{Q}_2-\delta \m{q}}}{2}  + (\m{Q}_1,\m{Q}_2) \to (-\m{Q}_1,-\m{Q}_2) + \text{h.c.},
\ee
where h.c. stands for the Hermitian conjugate. Next, we have $\pm 2\m{Q}_{1,2}$ umklapps:
\be
  \mathcal{H}^\textrm{uI}_2 = \sum_{\delta \m{q}} U \left[ a^\d_{\m{Q}_2+\delta \m{q}} a_{-\m{Q}_2+\delta \m{q}} - a^\d_{\m{Q}_1+\delta \m{q}} a_{-\m{Q}_1+\delta \m{q}} \right] +  (\m{Q}_1,\m{Q}_2) \to (-\m{Q}_1,-\m{Q}_2)
\ee
and 
\be
  \mathcal{H}^\textrm{uII}_2 = \sum_{\delta \m{q}} V \frac{ a^\d_{\m{Q}_1+\delta \m{q}} a^\d_{\m{Q}_1 - \delta \m{q}} + a^\d_{\m{Q}_2+\delta \m{q}} a^\d_{\m{Q}_2-\delta \m{q}}}{2} +  (\m{Q}_1,\m{Q}_2) \to (-\m{Q}_1,-\m{Q}_2) + \text{h.c.}
\ee
Finally, we write down $\pm \m{Q}_{1} \pm \m{Q}_{2}$ umklapps
\be
  \mathcal{H}^\textrm{uIII}_2 = \sum_{\delta \m{q}} W \left[ a^\d_{\m{Q}_1+\delta \m{q}} a_{\m{Q}_2+\delta \m{q}} - a^\d_{-\m{Q}_1+\delta \m{q}} a_{\m{Q}_2+\delta \m{q}} + a^\d_{\m{Q}_1+\delta \m{q}} a_{-\m{Q}_2+\delta \m{q}} - a^\d_{-\m{Q}_1+\delta \m{q}} a_{-\m{Q}_2+\delta \m{q}}  \right] + \text{h.c.}
\ee
and
\be
  \mathcal{H}^\textrm{uIV}_2 = \sum_{\delta \m{q}} Z \frac{a^\d_{\m{Q}_1+\delta \m{q}} a^\d_{\m{Q}_2-\delta \m{q}}    + a^\d_{\m{Q}_1+\delta \m{q}} a^\d_{-\m{Q}_2-\delta \m{q}} -  a^\d_{-\m{Q}_1+\delta \m{q}} a^\d_{\m{Q}_2-\delta \m{q}} - a^\d_{-\m{Q}_1+\delta \m{q}} a^\d_{-\m{Q}_2-\delta \m{q}} }{2} + \text{h.c.}
\ee
Pertinent remarks: (i) coefficients $B, U, V, W, Z$ include $E$ and $\rho^2$, so their dependence on $\delta \m{q}$ is not important, and they are calculated for $\delta \m{q}=0$, (ii) we neglect terms coupling the low-energy part of the spectrum with the high-energy one, e.g., $a^\d_{\m{Q}_1} a_{3 \m{Q}_1}$, and (iii) ingredients provided above constitute a minimal set to calculate magnon dispersion with $\mathcal{O}(E,h_\textrm{S}-h)$ accuracy near $\pm \m{Q}_{1,2}$ momenta. 

To derive the magnon spectrum, we write the Heisenberg equations of motion $\partial \hat{O}/\partial t =i [\mathcal{H}_2,\hat{O}]$ for Bose operators $a^\d_\m{q},a_\m{q}$, and obtain the system of linear equations for $\psi_{\delta \m{q}}$ [see Eq.~\eqref{wf}] in the form
\be \label{PsiEq}
  i \frac{d \psi_{\delta \m{q}}}{dt} = \hat{M} \psi_{\delta \m{q}},
\ee
where 
\be \label{Matr1}
  \hat{M} = \left(
  \begin{array}{cccccccc}
    C_x(\delta \m{q}) & B & -U & V & W & Z & W & Z \\
    -B & -C_x(\delta \m{q}) & -V & U & Z & W & Z & W \\
    -U & V & C_x(\delta \m{q}) & B & -W & -Z & -W & -Z \\
    -V & U & -B & -C_x(\delta \m{q}) & -Z & -W & -Z & -W \\
    W & -Z & -W & Z & C_y(\delta \m{q}) & -B & U & V \\
    -Z & W & Z & -W & B & -C_y(\delta \m{q}) & -V & -U \\
    W & -Z & -W & Z & U & V & C_y(\delta \m{q}) & -B \\
    -Z & W & Z & -W & -V & -U & B & -C_y(\delta \m{q}) \\
  \end{array}
\right).
\ee
Here we assume small-momenta expansion of couplings, so
\be
  C_x(\delta \m{q}) &=& A_1 \delta q_x^2+ A_2 \delta q_y^2 + A_3 \delta q_z^2 + S E + \frac{\rho^2}{4} \left(  3 J_Q - J_0 - 2 J_{\pm} \right), \\ 
  C_y(\delta \m{q}) &=& A_2 \delta q_x^2+ A_1 \delta q_y^2 + A_3 \delta q_z^2 + S E + \frac{\rho^2}{4} \left(  3 J_Q - J_0 - 2 J_{\pm} \right), \\
  B &=& S E + \frac{\rho^2}{4} \left(  J_0+ J_{2Q} - 2 J_{\pm} \right), \\
  U &=& \frac{\rho^2}{4} \left( 2 J_Q - J_0 - J_{2Q} \right), \\
  V &=& \frac{\rho^2}{4} \left( J_Q - J_0 \right), \\
  W &=& \frac{\rho^2}{4} \left( J_{\pm} - J_0 \right), \\
  Z &=& \frac{\rho^2}{4} \left( 2 J_Q - J_0 - J_{\pm} \right).
\ee

We are looking for eigenvalues and eigenvectors of $\hat{M}$. Thanks to its symmetries, it is possible to do so analytically. Due to the ``particle-hole'' symmetry, we have pairs of $\pm \omega$ eigenvalues. Hence, the spectrum consists of four branches. For the presentation of results, we also use expansions 
\be
  J_{\m{Q}_1+\delta \m{q}} - J_Q \approx A_1 \delta q^2_x + A_2 \delta q^2_y + A_3 \delta q^2_z, \\
  J_{\m{Q}_2+\delta \m{q}} - J_Q \approx A_2 \delta q^2_x + A_1 \delta q^2_y + A_3 \delta q^2_z.
\ee
There are two gapless modes. The first one is 
\be \label{magX}
  \omega_x(\delta \m{q}) \approx \sqrt{\left[ A_1 \delta q_x^2+ A_2 \delta q_y^2 + A_3 \delta q_z^2 \right] \left[ 2 S E + \frac{\rho^2}{2} (J_Q+ J_{2Q} - 2 J_{\pm}) \right]},
\ee
where $J_\pm \equiv J_{\pm \m{Q}_1 \pm \m{Q}_2}$. It corresponds to eigenvector $\psi_{\delta \m{q} \to 0} \to (1,-1,1,-1,0,0,0,0)^T$, and the second one is
\be \label{magY}
  \omega_y(\delta \m{q})  \approx \sqrt{\left[ A_2 \delta q_x^2+ A_1 \delta q_y^2 + A_3 \delta q_z^2 \right] \left[ 2 S E + \frac{\rho^2}{2} (J_Q+ J_{2Q} - 2 J_{\pm}) \right]},
\ee
for which $\psi_{\delta \m{q} \to 0} \to (0,0,0,0,1,1,-1,-1)^T$.
In real space, these Nambu-Goldstone modes represent phason excitations of the two respective components of the spin ordering~\eqref{SpinVL}. In the limit $\delta \m{q} \to 0$, the corrections to the spin structure are $\propto \hat{y} \cos{\m{Q}_1 \m{R}_j}$ and $\propto \hat{x} \sin{\m{Q}_2 \m{R}_j}$, respectively, which is evidently equivalent to the phase shift along $x$ or $y$ axes.

Next, there are two gapped ``optical'' modes. The first one has the frequency
\be \label{magP}
  \omega_+(\delta \m{q}) &=& \sqrt{4 S E (h_\textrm{S}-h) + \left[ (A_1+A_2) (\delta q^2_x + \delta q^2_y )+ 2 A_3 q^2_z \right] [S E + h_\textrm{S} - h ] }.
\ee 
In real space, this mode corresponds to in-phase oscillations of two fan structures' amplitudes and rotations of the vortex cores:
\be
  \delta S^x_j \propto (v-u) \cos{\m{Q}_2 \m{R}_j} \cos{\omega_+ t} + (u+v) \sin{\m{Q}_1 \m{R}_j} \sin{\omega_+ t}, \\
  \delta S^y_j \propto - (u+v) \cos{\m{Q}_2 \m{R}_j} \sin{\omega_+ t} + (v-u) \sin{\m{Q}_1 \m{R}_j} \cos{\omega_+ t}
\ee
with certain cumbersome $u,v$-coefficients. 

The second gapped mode frequency is
\be \label{magM}
  \omega_-(\delta \m{q}) &=& \sqrt{\rho^2 (J_Q-J_{2Q})\left[SE + \rho^2 (J_Q- J_{\pm}) \right] + \left[ (A_1+A_2) (\delta q^2_x + \delta q^2_y )+ 2 A_3 q^2_z \right] \left[ S E + \frac{\rho^2}{4} (5 J_Q - 4 J_{\pm} - J_{2Q}) \right]}.
\ee
In real space, this mode corresponds to out-of-phase oscillations of the two fan structure amplitudes and deformation of vortex cores:
\be
  \delta S^x_j \propto (u+v) \cos{\m{Q}_2 \m{R}_j} \cos{\omega_- t} + (u-v) \sin{\m{Q}_1 \m{R}_j} \sin{\omega_- t}, \\
  \delta S^y_j \propto (u-v) \cos{\m{Q}_2 \m{R}_j} \sin{\omega_- t} - (u+v) \sin{\m{Q}_1 \m{R}_j} \cos{\omega_- t},
\ee
with certain cumbersome $u,v$-coefficients. The low-energy part of the spectrum for the parameters used in the numerical simulations below (see Supplementary Note 7) is sketched in Fig.~\ref{fig:spec}, where the magnetic field $h=1.05$ lies in the middle of the vortex-lattice phase stability region.

\begin{figure}
    \centering
    \includegraphics[width=0.5\linewidth]{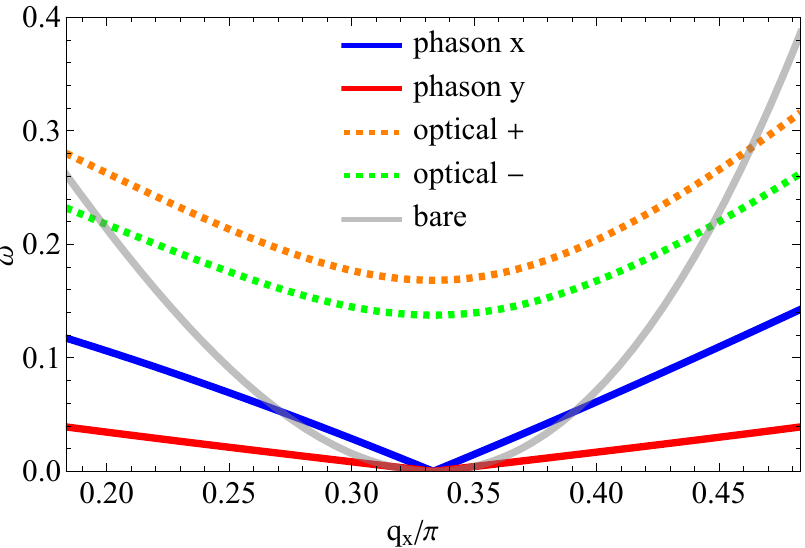}
    \caption{Low-energy part of the vortex lattice phase spectrum consists of four branches: two gapless phason modes with linear dispersion $\omega_{x,y}$ [Eqs.~\eqref{magX} and~\eqref{magY}] and two ``optical'' gapped modes $\omega_\pm$ [Eqs.~\eqref{magP} and~\eqref{magM}]. Here the modulation vector $Q=\pi/3$. The bare spectrum neglects anomalous and umklapp terms, see Eq.~\eqref{mag0}.   }
    \label{fig:spec}
\end{figure}

Finally, note that Eqs.~\eqref{magX} and~\eqref{magY} exhibit a peculiar property. The quantity $J_Q + J_{2Q} - 2 J_\pm$ is not necessary positive. It means that if $2 J_\pm > J_Q + J_{2Q}$, upon $h_\textrm{S} - h$ growth, the speed of phasons goes to zero. This manifests an instability towards a new ground state which occurs at
\be
  \rho^2_\textrm{C} = \frac{4 S E}{2 J_\pm - J_Q - J_{2Q}},
\ee
or, equivalently,
\be \label{supp:hc}
  h_\textrm{C} = h_\textrm{S} - S E \frac{5 J_Q - 4 J_0 - J_{2Q}}{2 J_\pm - J_Q - J_{2Q}}.
\ee

\subsection{Beyond the vortex lattice instability}

We have shown above that depending on the exchange interaction parameters, there can be an instability of the double-$Q$ vortex lattice state towards another phase. Moreover, the isotropic model (see Supplementary Note 5) and the mean-field approach (see Supplementary Note 4 and Fig.~\ref{fig_sans1}b of the main text) predict the transverse conical cycloid as the vortex lattice's main competitor. Finally, it can be shown that the single-$Q$ fan state does not exist at $h_\textrm{C}$ and cannot appear in the phase diagram.

Excluding the skyrmion lattice phase, which can be stabilized by biquadratic exchange and out-of-plane middle or easy axes, i.e., $F<0$ in our current model, we arrive at two possibilities of direct and indirect transitions between VL and TC phases at low temperatures. If the exchange satisfies the condition $2 J_\pm > J_Q + J_{2Q}$ and $2 J_\pm - J_Q - J_{2Q}$ is not small, we expect an intermediate phase to emerge for $h<h_\textrm{C}$. Its analytical theory is challenging, so we performed numerical Monte Carlo simulations to clarify its properties.   

Importantly, at $h=h_\textrm{C}$, the nature of low-energy excitations drastically changes. Instead of phason modes with $\psi_{\delta \m{q} \to 0} \to (1,-1,1,-1,0,0,0,0)^T$ and 
$\psi_{\delta \m{q} \to 0} \to (0,0,0,0,1,1,-1,-1)^T$, we have excitations characterized by $\psi_{\delta \m{q} \to 0} \to (1,0,1,0,0,0,0,0)^T$ and $\psi_{\delta \m{q} \to 0} \to (0,0,0,0,1,0,-1,0)^T$ (as well as their Hermitian conjugate counterparts for negative frequencies). In real space they correspond to longitudinal spin-density waves $\propto \hat{x} \cos{\m{Q}_1 \m{R}_j}$ and \textbf{$\propto \hat{y} \sin{\m{Q}_2 \m{R}_j}$}, respectively. So, at $h<h_\textrm{C}$, for the ground state, we expect either a double-$Q$ superposition of transverse conical cycloids or a double-$Q$ structure with one transverse conical cycloid and SDW, which we dub a cycloid-fan (CF) state. From the analytical theory perspective, the outcome depends on higher-order terms, which are hardly possible to derive. 

So, to test the physics beyond the instability, we perform classical numerical simulations.
At a given magnetic field and $T=0$, we optimize the classical energy of the model~\eqref{supp:Hmodel} with exchange coupling up to third-nearest neighbors, see Supplementary Note 7 below for details.
For all chosen parameter sets, we observed the structure with three in-plane order parameter components 
\be \label{sCS}
  \m{s}_j &\approx& s \hat{y} \sin{\m{Q}_1 \m{R}_j} + p \hat{x}  \sin{\m{Q}_2 \m{R}_j} + q \hat{x} \cos{\m{Q}_1 \m{R}_j} + m \hat{z},
\ee
i.e., superposition of a conical cycloid and spin-density wave, as a (meta)stable state for $h<h_\text{C}$ (or its counterpart with $\m{Q}_1 \leftrightarrow \m{Q}_2$). Notably, this structure implies weak higher-harmonics $\m{Q}_1 \pm \m{Q}_2$.
Finally, for yet weaker fields, as expected, we have either $\m{Q}_1$ or $\m{Q}_2$ transverse conical cycloid with spins rotating in the $xy$ plane.

More insights on the phase transition sequence at low-$T$ can be obtained using the energy of the VL phase~\eqref{EVL} and the following estimate for the transverse conical structure~\cite{utesov2021phase}: 
\be \label{ETC}
  \mathcal{E}_{\textrm{TC}}=- h S - \frac{S^2}{2}(J_0 - 2 F) - \frac{(h_\textrm{S}-h-S E)^2}{2(J_Q - J_0)} - \frac{S^2 E^2}{J_Q - J_{2Q}}.
\ee
A simple calculation then shows that the transition field estimates as
\be \label{htc}
  h_{\text{TC}} \approx h_\text{S} - SE\left(1 - \sqrt{\dfrac{4(J_Q-J_0)}{5J_Q - 4 J_0 - J_{2Q}}} \right)^{-1}.
\ee
We want the model parameters to produce $h_\text{C} > h_\text{TC} $ to observe the predicted intermediate double-$Q$ phase. 
By comparing Eqs.~\eqref{supp:hc} and~\eqref{htc}, we obtain the condition
\be \label{Jcond}
  4 (J_Q-J_0) (5J_Q -4 J_0-J_{2Q}) > (6 J_Q - 4 J_0 - 2 J_\pm)^2.
\ee
Apparently, larger $J_\pm$ values close to $J_Q$ again favor the CF phase.

\setcounter{section}{7}
\setcounter{subsection}{0}
\section*{Supplementary Note 7: Numerical Simulations}

\subsection{Lattice model}

For the square lattice, we consider the $J_1-J_2-J_3$ Hamiltonian on a simple square lattice with the Heisenberg exchange term, Zeeman term, and anisotropic exchange contribution~\eqref{supp:Hmodel}.
The model is intended to qualitatively capture properties of \EGA~at low temperatures. It can be considered as a projection of the crystal structure on the basal plane and a description in terms of a twice-smaller unit cell with one magnetic ion. Hence, we want to have the modulation vectors to be along the square diagonals,  i.e., $\m{Q}_{1,2} = (Q,\pm Q)$.
The anisotropic term is designed to make directions perpendicular to $\m{Q}_{1,2}$ preferred for spins in reciprocal space. Explicitly, we write
\be \label{Hlatt}
  \mathcal{H}_\text{EX} &=& -J_1 \sum_{j} \left( \m{S}_j \cdot \m{S}_{j+x} + \m{S}_j \cdot \m{S}_{j+y} \right) + J_2 \sum_{j} \left( \m{S}_j \cdot \m{S}_{j+2 x} + \m{S}_j \cdot \m{S}_{j+2 y} \right)   + J_3 \sum_{j} \left( \m{S}_j \cdot \m{S}_{j+x + y} + \m{S}_j \cdot \m{S}_{j+x-y} \right), \nn \\
  \mathcal{H}_\text{Z} &=& - \sum_j  \m{h} \cdot \m{S}_j, \\
  \mathcal{H}_\text{AN} &=& F \sum_j (S^z_j)^2 - E_0 \sum_j \Biggl[  \left(\frac{\hat{x}-\hat{y}}{\sqrt{2}} \cdot \m{S}_j \right)^2 +  \left(\frac{\hat{x}+\hat{y}}{\sqrt{2}} \cdot \m{S}_j \right)^2  \nn \\ &&- \left(\frac{\hat{x}-\hat{y}}{\sqrt{2}} \cdot \m{S}_j \right) \left(\frac{\hat{x}-\hat{y}}{\sqrt{2}} \cdot \m{S}_{j+x+y} \right) - \left(\frac{\hat{x}+\hat{y}}{\sqrt{2}} \cdot \m{S}_j \right) \left(\frac{\hat{x}+\hat{y}}{\sqrt{2}} \cdot \m{S}_{j+x-y} \right) \Biggr]. \nn
\ee
Here $\m{S}_j$ is a unit-length spin at site $\m{R}_j=(j_x,j_y)$. We take the lattice parameter to be $1$ and label the lattice sites by pairs of integers so that $j+x$ is the site with $\m{R}_j=(j_x+1,j_y)$, etc. Terms $\propto E$ provide momentum-dependent compass anisotropy perpendicular to respective modulation vectors $\m{q} = \m{Q}_{1,2}$. We can define axes $\hat{x}^\prime = (\hat{x} - \hat{y})/\sqrt{2}$ and $\hat{y}^\prime = (\hat{x} + \hat{y})/\sqrt{2}$ perpendicular to $\m{Q}_1$ and $\m{Q}_2$, respectively. Using them, after the Fourier transform, the compass anisotropy reads
\be
  \mathcal{H}_\text{CA} = - E_0 \sum_\m{q} \left\{ [1- \cos{(q_x+q_y)}] {S}^{x^\prime}_\m{q} {S}^{x^\prime}_{-\m{q}}  + [1- \cos{(q_x-q_y)}] {S}^{y^\prime}_\m{q} {S}^{y^\prime}_{-\m{q}} \right\}. \nn \\
\ee
This form yields the desired expression~\eqref{Han} at $\m{q} = \m{Q}_{1,2}$: for $\m{q} = \m{Q}_1$ the second bracket $1-\cos{(q_x-q_y)}=0$ and the first one $1-\cos{(q_x+q_y)}=1 - \cos{2Q}$.

It is easy to show that for the $J_1-J_2-J_3$ on a square lattice with ferromagnetic $J_1$, to have the diagonal modulation vectors $(Q,\pm Q)$ as maxima of $J_\m{q}$, we need $2 J_2>J_3$. In this case, $Q$ is determined by
\be
  \cos{Q} = \frac{J_1}{2(2J_2+J_3)}.
\ee
Notably, if we try to tune the model to reproduce experimentally observed $Q=\pi/5$, we face a problem. To maximize $J_\pm$ [see Eq.~\eqref{Jcond}] and the range of the intermediate phase stability, we should take the limit $J_3 \to 2 J_2$ for which $J_{\m{Q}_{1,2}} \approx J_{\m{Q}^\prime}$ for $\m{Q}^\prime=(Q^\prime,0)$ or $\m{Q}^\prime=(0, Q^\prime)$, where
\be
  \cos{Q^\prime} = \frac{J_1 - 2 J_3}{4 J_2},
\ee
which means that structures modulated along square edges can emerge. Even if we try to work near the $J_3 \to 2 J_2$ limit, we see that $h_\text{C}$ is only slightly larger than $h_\text{TC}$ and the intermediate phase can be observed in a tiny range of magnetic fields. We believe that this issue can be treated by including more couplings, thus making the exchange interaction variation for small $\m{q}$ more pronounced. However, this will make the model too complex for analysis and comparison with analytical predictions.

Instead, we take a larger $Q = \pi/3$ for our simulations. It naturally yields well-separated $J_Q$ and $J_0$ values (unlike $\pi/5$), as well as more freedom in tuning the analytically predicted values $h_\text{C}$ and $h_\text{TC}$. Notably, six-site periodicity does not lead to pronounced pinning effects or efficient harmonic mixing. The value of $Q$ dictates system sizes divisible by 6, e.g., $24 \times 24$. 

For our numerical results presented in Fig.~\ref{fig4} of the main text, we used the parameter set  $Q=\pi/3, S=1,J_1=1,J_2=10/37 \approx 0.27, J_3=17/37 \approx 0.46$ and the anisotropy $E_0=0.045, F=0.01$, with the corresponding $E = 1.5 E_0 = 0.0675$. Our analytical expectations according to Eqs.~\eqref{hs},~\eqref{supp:hc} and~\eqref{htc} are $h_\text{S}  \approx 1.155$, $h_\text{C}  \approx 0.98$, and $h_\text{TC}  \approx 0.92$.

\subsection{Simulations details}

Real-space spin relaxation simulations were performed for the magnetic Hamiltonian in Eqs.~\eqref{Hlatt} using projected gradient descent with the Barzilai--Borwein step size~\cite{Barzilai1988}, which preserves the unit length of each spin~\cite{Kim2023, Kim2023PRB, Kim2025}.
Technically, we consider classical unit spins $\mathbf S_j$ on an $L\times L$ square lattice with periodic boundary conditions
Collecting all spin components into a single vector $\mathbf s=(S_1^x,\dots,S_N^x,S_1^y,\dots,S_N^y,S_1^z,\dots,S_N^z)^{\rm T}$ with $N=L^2$, the energy is written as
\begin{equation}
E(\mathbf s) = \mathbf s^{\rm T}\mathsf H\,\mathbf s + \mathbf b^{\rm T}\mathbf s,
\end{equation}
where $\mathsf H$ is a real symmetric $3N\times3N$ matrix containing the exchange and anisotropy terms and $\mathbf b=-h\,(0,\dots,0,1,\dots,1)^{\rm T}$ represents the Zeeman coupling to the field $h$ along $\hat z$. Each initial state, specified below, is relaxed by projected gradient descent on the unit spheres. The gradient of the energy, $\mathbf g=\partial E/\partial\mathbf s=2\mathsf H\mathbf s+\mathbf b$, equals minus the effective field acting on the spins. Because the spin length is fixed, only its component tangent to the unit sphere is relevant,
\begin{equation}
\mathbf G_j = \mathbf g_j - (\mathbf g_j\cdot\mathbf S_j)\,\mathbf S_j ,
\end{equation}
where $\mathbf g_j$ denotes the three components of $\mathbf g$ at site $j$, so that $|\mathbf G_j|=|\mathbf S_j\times\mathbf B_j^{\rm eff}|$ is the torque on spin $j$. At iteration $n$ the spins are updated as
\begin{equation}
\mathbf S_j^{(n+1)} = \frac{\mathbf S_j^{(n)} - \tau_n\,\mathbf G_j^{(n)}}{\left|\mathbf S_j^{(n)} - \tau_n\,\mathbf G_j^{(n)}\right|},
\end{equation}
where the normalization restores the unit length. The step size is chosen by the Barzilai--Borwein rule,
\begin{equation}
\tau_n = \min\left[\max\left(\frac{\sum_j|\Delta\mathbf S_j|^2}{\sum_j\Delta\mathbf S_j\cdot\Delta\mathbf G_j},\ 10^{-4}\right),\ 1\right],
\qquad \Delta\mathbf S_j=\mathbf S_j^{(n)}-\mathbf S_j^{(n-1)}, \quad \Delta\mathbf G_j=\mathbf G_j^{(n)}-\mathbf G_j^{(n-1)},
\end{equation}
which estimates the inverse curvature of the energy along the last step, with $\tau_0=0.05$ and $\tau_n=0.05$ whenever the denominator is not positive. This adaptive step accelerates the convergence along soft directions, which is particularly relevant near continuous transitions. The iteration stops when the largest torque satisfies $\max_j|\mathbf G_j|<10^{-9}$, which ensures that the final configuration is a stationary point of the energy, or when the number of iterations reaches $2\times10^5$ for the $6\times6$ cell and $5\times10^5$ for the larger lattices.

The initial configurations for the candidate states discussed in the Main Text are the transverse conical cycloid (TC), the double-fan vortex lattice (VL), and the cycloid--fan state (CF), together with the field-polarized state (FP). They read
\begin{align}
\mathbf S_j^{\rm TC} &= c_j\left[\hat x'\cos\left(\mathbf Q_1\!\cdot\!\mathbf R_j\right) + \hat y'\sin\left(\mathbf Q_1\!\cdot\!\mathbf R_j\right)\right] + m_j\,\hat z, \\
\mathbf S_j^{\rm VL} &= c_j\left[\hat y'\cos\left(\mathbf Q_2\!\cdot\!\mathbf R_j\right) + \hat x'\sin\left(\mathbf Q_1\!\cdot\!\mathbf R_j\right)\right] + m_j\,\hat z, \\
\mathbf S_j^{\rm CF} &= c_j\Big[0.8\,\hat x'\sin\left(\mathbf Q_1\!\cdot\!\mathbf R_j\right)
+ 0.5\,\hat y'\sin\left(\mathbf Q_2\!\cdot\!\mathbf R_j\right)
+ 0.5\,\hat y'\cos\left(\mathbf Q_1\!\cdot\!\mathbf R_j\right)\Big] + m_j\,\hat z, \\
\mathbf S_j^{\rm FP} &= \hat z,
\end{align}
where the site-dependent amplitudes $c_j$ and $m_j$ are fixed by the unit-length condition $|\mathbf S_j|=1$. Specifically, for each state, the values of $c_j$ and $m_j$ are initialized with the uniform values
\begin{equation}
  m = \min\left(h/h_\text{S},\ 0.98\right), \qquad c = \sqrt{1-m^2}, \qquad h_\text{S} = 1.155,
\end{equation}
and then rescaled as $c_j=c/n_j$ and $m_j=m/n_j$, where $n_j$ is the length of the corresponding form evaluated with $c_j=c$ and $m_j=m$. Here, $m$ is chosen close to the magnetization expected for conical states, $m\approx h/h_S$, and the CF coefficients are only a rough starting point. For the TC state $n_j=1$, so that $c_j=c$ and $m_j=m$, whereas for the VL and CF states the unit-length condition makes $c_j$ and $m_j$ site-dependent and thereby introduces modulation of $S_j^z=m_j$ and the higher harmonics required by the constraint. The subsequent relaxation then determines the site dependence of the amplitudes, including $c_j$ and $m_j$, by minimizing the energy. No random noise is added to these configurations, so that they retain the periodicity of $\mathbf Q_{1,2}$ during the relaxation. Since this periodicity spans six lattice sites along $x$ and $y$, the energy per spin and the order parameters of the candidate states are independent of $L$ for $L$ a multiple of six, and we therefore relax them on the $6\times6$ cell.

The field step was $0.01$, refined to $0.0005$ near the phase boundaries. At each field, the relaxed state with the lowest energy was taken as the ground state, which yields the phase diagram in Fig.~\ref{fig4} of the main text. The observed phase transition fields are $h_\text{S} \approx 1.155, \, h_\text{C} \approx 0.998, \, h_\text{TC} \approx 0.910$ in a good agreement with analytical expectations.

\begin{figure}
\centering
\includegraphics[width=\linewidth]{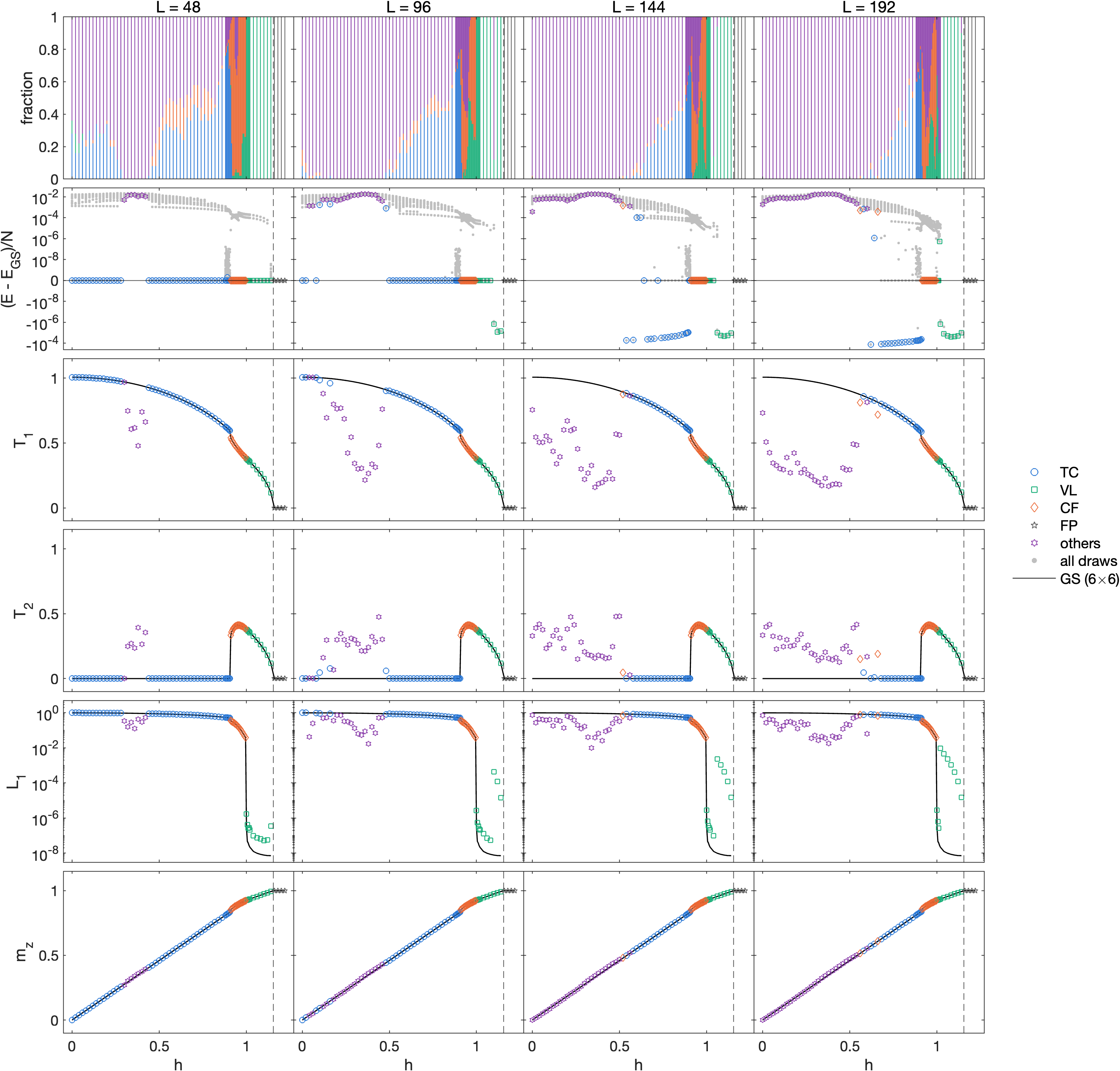}
\caption{Relaxed states obtained from fifty random initial configurations on lattices with $L=48$, $96$, $144$, and $192$ (columns from left to right) as a function of the field $h$. From top to bottom, the rows show the fraction of the relaxations ending in each class described in Supplementary Note~7, the energy per spin measured from the ground-state energy $E_{\rm GS}$ of the $6\times6$ cell at the same $h$, plotted as $(E-E_{\rm GS})/N$ on a symmetric logarithmic scale that is linear for $|E-E_{\rm GS}|/N<10^{-10}$, and $T_1$, $T_2$, $L_1$ (logarithmic scale), and $m_z$. In the energy panels, grey dots show all relaxations and colored markers the lowest-energy relaxation at each $h$, and negative values indicate states below $E_{\rm GS}$. The order parameters are those of the lowest-energy relaxation, evaluated at the two dominant peaks of its spin structure factor. Marker shapes and colors indicate the class of the relaxed state. The black lines show the ground state of the $6\times6$ cell, and the dashed line marks the saturation field $h_S$.}
\label{fig:S_random}
\end{figure}

The candidate configurations restrict the relaxation to states with periodicity of $\mathbf Q_{1,2}$. To search for the ground state without such a bias, and to check whether a state outside the candidate states has a lower energy, we additionally relax random configurations,
\begin{equation}
  \mathbf S_j^{\rm rand} = \frac{\mathbf r_j}{|\mathbf r_j|}, \qquad \mathbf r_j \sim \mathcal N(0,\,\mathrm I_3),
\end{equation}
where the three components of $\mathbf r_j$ are drawn independently from the standard normal distribution at each site. We use fifty independent draws and relax them on lattices with $L=48$, $96$, $144$ and $192$, which are not restricted to the periodicity of the candidate states, over the range of fields $0 \leq h \leq 1.22$.
Each relaxed state is characterized by the two dominant peaks $\mathbf q_1$ and $\mathbf q_2$ of its in-plane spin structure factor and classified as FP if $m_z>1-10^{-6}$, as TC if the amplitude at $\mathbf q_2$ is less than $10\%$ of that at $\mathbf q_1$, as CF or VL otherwise depending on whether its larger longitudinal amplitude exceeds $H_{\rm harm}$, and as others if less than $80\%$ of the in-plane modulation weight is carried by $\mathbf q_{1,2}$, their harmonics, and their combinations. Figure~\ref{fig:S_random} shows that the random relaxations confirm the phase diagram obtained from the $6\times6$ cell. For all $L$, the lowest-energy relaxations follow the same sequence of TC, CF, VL, and FP states, and in the CF window they reach the CF state with the energy of the $6\times6$ cell. At $h\lesssim0.5$ for $L\ge96$, the random relaxations remain in metastable states about $10^{-2}$ per spin above $E_{\rm GS}$, and in parts of the TC and VL phases they lie slightly below $E_{\rm GS}$ while retaining the class of the ground state, as examined below.

\begin{figure}
\centering
\includegraphics[width=\linewidth]{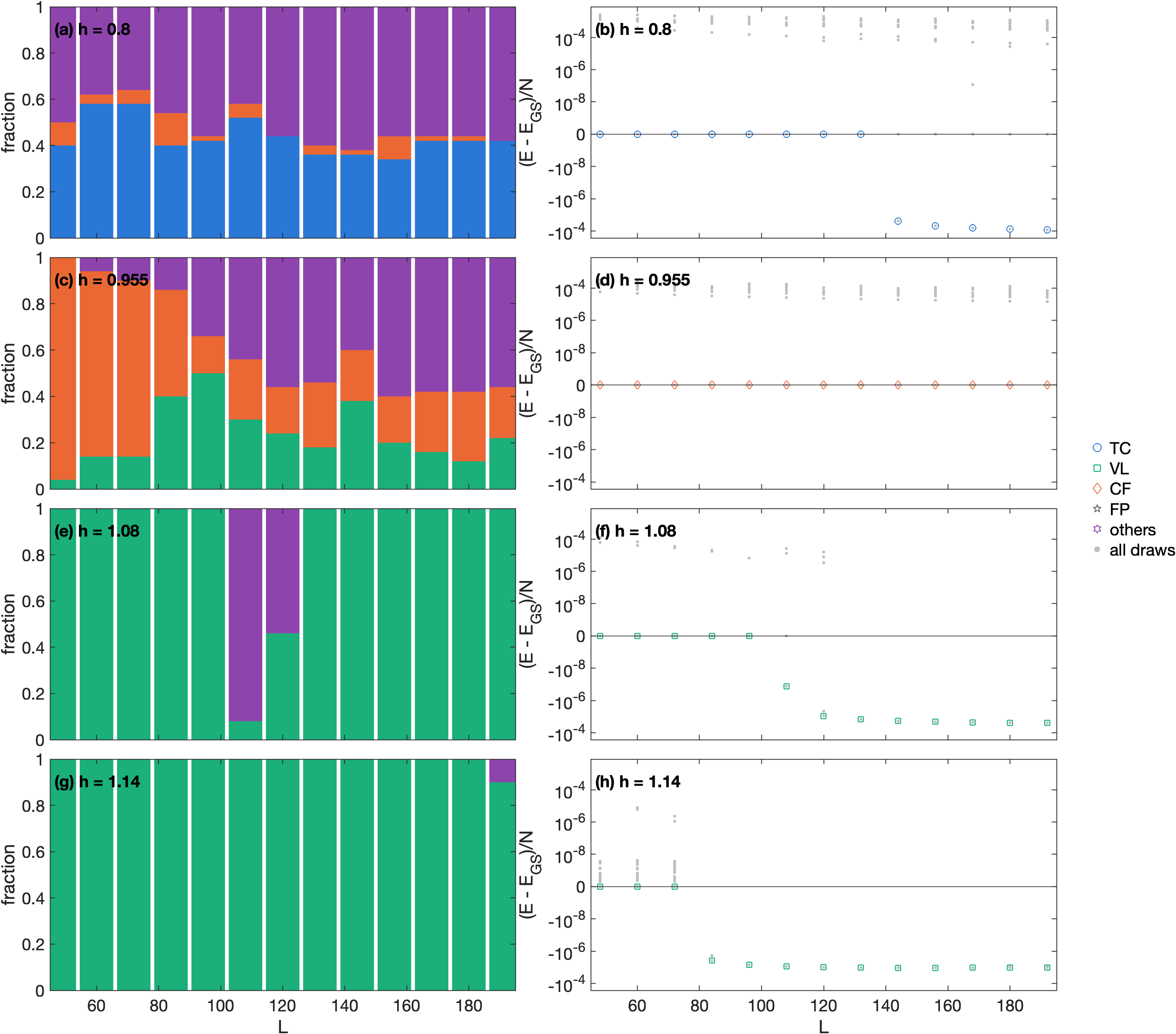}
\caption{Relaxed states obtained from fifty random initial configurations as a function of the linear system size $L=48, 60, 72, \dots, 192$ at (a), (b) $h=0.80$, (c), (d) $h=0.955$, (e), (f) $h=1.08$, and (g), (h) $h=1.14$, which lie in the TC phase, in the CF phase, in the VL phase, and in the VL phase near $h_S$, respectively. The left panels show the fraction of the relaxations ending in each class described in Supplementary Note~7. The right panels show the energy per spin measured from the ground-state energy $E_{\rm GS}$ of the $6\times6$ cell, plotted as $(E-E_{\rm GS})/N$ on a symmetric logarithmic scale that is linear for $|E-E_{\rm GS}|/N<10^{-10}$, where negative values indicate states below $E_{\rm GS}$. Grey dots show all relaxations and colored markers the lowest-energy relaxation at each $L$, with marker shapes and colors indicating its class.}
\label{fig:S_size}
\end{figure}

Finally, we examine the dependence on the system size by relaxing fifty random initial configurations for $L=48$, $60$, $72$, $\dots$, $192$ at $h=0.80$, $0.955$, $1.08$, and $1.14$, which lie in the TC phase, in the CF phase, in the VL phase, and in the VL phase near $h_S$, respectively. Figure~\ref{fig:S_size} presents the fraction of the random relaxations ending in each class and $(E-E_{\rm GS})/N$ of the relaxed states as a function of $L$. At $h=0.955$, the lowest-energy relaxation is the CF state with the energy of the $6\times6$ cell for all $L$, although the fraction of relaxations reaching it decreases with $L$ as more relaxations remain in metastable states. At $h=0.80$ for $L\ge144$, and at $h=1.08$ and $1.14$ for $L\ge108$ and $L\ge84$, respectively, the lowest-energy relaxations are TC and VL states with energies below $E_{\rm GS}$ by about $10^{-6}$--$10^{-5}$ per spin. We attribute these lower energies to a slight shift of the modulation vector from $\pi/3$, which the larger lattices allow but the $6\times6$ cell does not, and the relaxed states retain the class of the ground state at the same field. Since the CF energy is not lowered in this way, such shifts could narrow the CF window, but energy differences of this size move the phase boundaries by an estimated $10^{-3}$ or less, so that the phase diagram in Fig.~\ref{fig4} is unaffected.

Taken together, these tests address the two restrictions of the calculation on the $6\times6$ cell. The relaxations from random initial configurations remove the bias of the candidate states, since they start from configurations without any imposed spin structure, and the variation of $L$ allows modulation vectors other than $\mathbf Q_{1,2}=(\pi/3)(1,\pm1)$, since larger lattices admit wave vectors on a finer grid. Despite this freedom, the lowest-energy relaxations are always among the TC, CF, VL, and FP states obtained on the $6\times6$ cell, and they appear in the same sequence with increasing field. The only effect of the additional freedom is a slight lowering of the TC and VL energies through a small shift of the modulation vector, which leaves the classes of the ground states and the phase boundaries in Fig.~\ref{fig4} of the main text unchanged.

\end{document}